\documentclass[pdflatex,sn-mathphys-num]{sn-jnl}%
\usepackage{graphicx}%
\usepackage{multirow}%
\usepackage{amsmath,amssymb,amsfonts}%
\usepackage{amsthm}%
\usepackage{mathrsfs}%
\usepackage[title]{appendix}%
\usepackage{xcolor}%
\usepackage{textcomp}%
\usepackage{manyfoot}%
\usepackage{booktabs}%
\usepackage{algorithm}%
\usepackage{algorithmicx}%
\usepackage{algpseudocode}%
\usepackage{listings}%
\usepackage{gensymb}

\begin{document}

\title[Article Title]%
{Injecting new chemistry into a machine-learned coarse-grained protein foundation model}

\author[1,]{Luca Sagresti}
\equalcont{These authors contributed equally to this work.}
\author[1,]{Lorenzo Giambagli}
\equalcont{These authors contributed equally to this work.}
\author[1]{Jacopo Venturin}
\author[1]{Klara Bonneau}
\author[1,*]{Cecilia Clementi}

\affil[1]{Department of Physics, Freie Universit\"at Berlin, Arnimallee 12, 14195, Berlin, Germany}
\affil[*]{\textit{Corresponding author: \url{cecilia.clementi@fu-berlin.de}}}

\abstract{Transferable machine-learned coarse-grained (MLCG) models have been proposed for proteins, and are able to simulate unseen systems accurately at a fraction of the cost of atomistic methods. But they inherit a rigid limitation: if a protein contains chemistry absent from training, such as a bound metal ion, the model cannot represent it without retraining from scratch.
We show how to teach new chemistry to an existing protein MLCG model without retraining and without access to its original training data. Our method, ALoRA, introduces a small set of new parameters that switch on only when the new chemical species is present, maintaining all previously learned interactions untouched. This approach avoids a common failure of standard adaptation methods, where fine-tuning subtly corrupts previously learned crucial information.
We use this approach to enrich an MLCG model to simulate zinc proteins, an abundant class of proteins rarely modeled explicitly. The enriched MLCG model is validated across zinc-finger proteins and human metallothionein 2. This work offers a practical recipe to extend biomolecular foundation models to new chemistry incrementally, one species at a time, completely avoiding forgetting, and establishes MLCG as a viable approach to simulate more complex protein systems.}


\maketitle
\section{Introduction}\label{sec:intro}
Atomistic molecular dynamics (MD) simulations with classical force fields are routinely used to study the folding and conformational changes of medium-size proteins on microsecond-to-millisecond timescales~\cite{lindorff2011fast,piana2013atomic,peng2019active,suomivuori2020molecular}. The accuracy of such simulations, however, is limited by the empirical functional forms of the the force fields~\cite{wang2024ab,unke2024biomolecular,bonneau2026breaking}. Advances in deep learning have made it possible to systematically overcome this limitation with machine-learned interatomic potentials (MLIPs). When trained on large amounts of chemically diverse high-accuracy quantum-mechanical data, these models are normally referred to as foundational MLIPs, which combine near-quantum-mechanical accuracy with transferability across multiple chemical domains~\cite{kovacs2025mace,Kabylda2025}. The gain in accuracy comes, however, at a much higher computational cost, restricting the accessible timescales and system sizes well below those reached by classical MD.
This limitation is particularly severe for large systems, e.g., biological molecules and complexes~\cite{Clementi2008, stevens2023molecular, noid2024rigorous, charron2025navigating}.
Coarse-graining (CG) offers a way to overcome it: by projecting the system onto a reduced set of degrees of freedom and integrating out the fast motions, CG models are much cheaper to simulate, extending the accessible timescales and system sizes~\cite{Clementi2000,Clementi2008,machado2019sirah,souza2021martini,borges2023pragmatic}. In bottom-up coarse-graining, an effective potential is sought for the CG model that reproduces the equilibrium distribution of the atomistic system in the reduced space~\cite{noid2008multiscale, noid2013perspective, jin2022bottom, noid2024rigorous}. This so called potential of mean force (PMF), is a complex, many-body function of the CG coordinates, because several atomistic degrees of freedom are renormalized into a small number of CG beads. Such a function is difficult to represent with simple functional forms, and this is where machine-learned coarse-grained (MLCG) models come into play. In the force-matching formalism~\cite{izvekov2005multiscale, noid2008multiscale, kramer2023statistically}, the PMF is approximated variationally by minimizing the mean squared difference between the forces it generates and the atomistic forces mapped onto the CG space. This turns coarse-graining into a regression problem that neural networks are well suited to solve~\cite{John2017,Zhang2018,wang2019machine,husic2020coarse}.
Building on this framework, a transferable MLCG model trained on a large and diverse set of proteins has recently been shown to accurately simulate sequences absent from its training set, a key property of foundation models~\cite{charron2025navigating}. However, the ``chemical vocabulary’’ of such a model is fixed: it can act only on the CG bead types on which it was trained, describing the 20 standard amino acids. Additional chemical species, such as metal ions, therefore cannot be represented, and retraining the model from scratch whenever a new species is introduced would be prohibitively expensive.

Fine-tuning the model on the comparatively small datasets available for the new chemistry, on the other hand, exposes it to catastrophic forgetting, the degradation of previously learned behavior when a network is updated on new data. Similar problems have been tackled for atomistic MLIPs based on graph neural networks (GNNs), where parameter-efficient fine-tuning methods have been used to mitigate it. Among these, low-rank adaptation (LoRA), originally introduced for language and vision models~\cite{hu2022lora,dettmers2023qlora,ruiz2023dreambooth,jia2022visual}, has recently been brought to molecular GNNs~\cite{li2024adaptergnn} and to MLIPs, including symmetry-preserving variants~\cite{wang2025elora,tompa2026fine}. These schemes rely on the small rank of the update to limit forgetting, but the update is shared across all inputs and therefore still perturbs every pre-trained interaction.

To overcome this limitation, we propose an Atom-aware Low-Rank Adaptation (ALoRA), and we demonstrate it on the MLCG architecture~\cite{charron2025navigating} for force-matching tasks. The low-rank correction is conditioned on the interacting beads, an idea already explored outside chemistry~\cite{pfeiffer2020mad,mahabadi2021parameter}, and is exactly inert whenever only previously known types are involved. As a result, the learned interactions of the pre-trained model are left untouched, and catastrophic forgetting is eliminated by construction rather than mitigated. Our main contribution is a computationally inexpensive protocol, grounded in physicochemical intuition and in the architectural properties of force-matched MLCG models, that extends a pre-trained model to entirely new chemical species through a minimal, local adaptation, while preserving its learned interactions exactly. As a test case, we introduce zinc ions and learn an explicit non-bonded potential for their interaction with proteins. Previous explicit-metal CG force fields encoded such interactions through hand-tuned Lennard-Jones-like parameters~\cite{klein2020coarse,garay2021sirah}. Here, instead, the effective metal--protein chemistry is learned at the CG level directly from atomistic simulations.

To asses the generalization capability of the adapted model we test it on seven zinc-containing systems, none of which appears in either the pre-training or the fine-tuning dataset, chosen to probe successively harder levels of extrapolation: four zinc-finger proteins (PDB 1K81, 2YRH, 2EPC, 7SEK) spanning the \textit{Cys}$_4$, \textit{Cys}$_2$\textit{His}$_2$ and \textit{Cys}$_3$\textit{His}$_1$ motifs and including a two-site multinuclear case; the R6 human insulin hexamer (1AI0), in which zinc bridges the subunits and holds the oligomer together; a $\sim$200-residue $\beta$-carbonic anhydrase (5BQ1); and the seven-zinc human metallothionein-2 (MT2). On metal-free systems, the adapted model is identical to the pre-trained one as a direct consequence of its architecture. On the metalloproteins, the ALoRA model keeps the zinc ions bound, whereas a standard LoRA of the same rank loses them. The ALoRA-adapted model also keeps the proteins closer to their native states and their zinc sites significantly closer to the crystal structures than the pre-trained model does.

\begin{figure}[H]
    \centering
    \includegraphics[width=\linewidth]{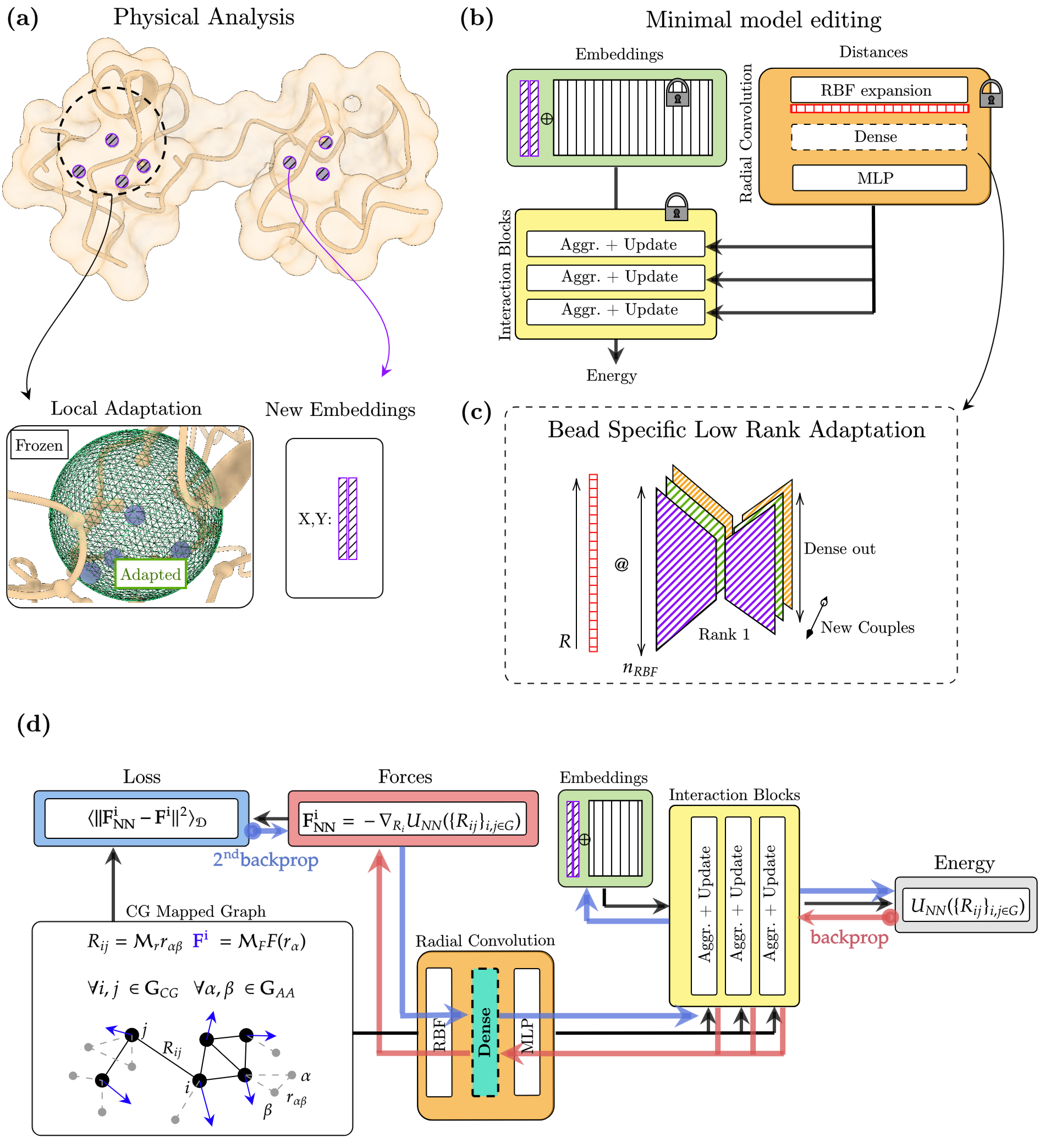}
    \caption{
    \textbf{Overview of the proposed parameter-efficient fine-tuning strategy for coarse-grained (CG) foundation models.
    }
\textbf{(a)} \textit{Physical analysis} of the molecular system identifies the local chemical environment surrounding new, unseen chemical species (zinc ions shown as purple beads, dashed circle indicating interaction range). This analysis determines which regions of the interaction network require adaptation (within the green mesh, ``Adapted'') and which can remain frozen (``Frozen''), minimizing interference with the pretrained knowledge. It also fixes the new trainable embedding vectors ($X$, $Y$) associated with the novel species.
\textbf{(b)} \textit{Minimal model editing} scheme applied to the MLCG
architecture. New trainable embedding vectors are appended ($\oplus$) to the existing embedding table for each novel chemical species (purple), while all other embeddings and the interaction blocks remain unchanged (lock symbol). Within the radial-convolution branch, LoRA is applied exclusively to the \textit{first} dense layer following the radial basis function (RBF) expansion (red outline), leaving the multi-layer perceptron (MLP) and all downstream parameters frozen.
\textbf{(c)} Detail of the \textit{atom-pair-specific low-rank adaptation}. The RBF feature vector, encoding the pairwise atom distances $R$ (dimension $n_{\text{RBF}}$), is processed by a rank-1 LoRA update applied via conventional matrix multiplication (@). The update is instantiated specifically for the newly added atom types, so that its ``Dense out'' output introduces only the new couplings (``New Couples'') required by those types, while leaving the response  of the pretrained species unchanged.
\textbf{(d)} \textit{Force-matching training and gradient flow.} Coarse-grained distances and forces are obtained from the all-atom (AA) configuration through the linear mapping operators, $R_{ij} = \mathcal{M}_r\, r_{\alpha\beta}$ and $\mathbf{F}^{i} = \mathcal{M}_F\, F(r_\alpha)$, defined over the CG and AA graphs ($\forall i,j \in \mathbf{G}_{CG}$, $\forall \alpha,\beta \in \mathbf{G}_{AA}$).
The network evaluates the energy $U_{NN}(\{R_{ij}\}_{i,j\in G})$ in the forward pass (black arrows). Predicted forces are recovered as the gradient of this energy with respect to the CG coordinates,  $\mathbf{F}^{i}_{NN} = - \nabla_{R_i} U_{NN}(\{R_{ij}\}_{i,j\in G})$, computed by a first backpropagation through the model (red, ``backprop''). The training  objective is the mean squared force error over the dataset,  $\langle \lVert \mathbf{F}^{i}_{NN} - \mathbf{F}^{i} \rVert^{2}\rangle_{\mathcal{D}}$,  and its gradient with respect to the trainable parameters is obtained through a second backpropagation (blue, ``2\textsuperscript{nd} backprop''). Only the LoRA-adapted dense layer and the newly added embeddings receive updates. All  frozen components are traversed but not modified.}
    \label{fig:abstract}
\end{figure}

\section{Results}\label{sec:results}
Our approach begins by identifying the regions of the GNN model most suitable for fine-tuning. To do so, we combine a singular-value decomposition of its layers (Sec.~\ref{subsec:svd}) with an analysis of the gradient structure of the force-matching loss used during training. We show that this targeted adaptation extends a transferable MLCG protein model with a learned non-bonded potential for metal ions, while avoiding catastrophic forgetting by construction. We validate this approach on systems of increasing structural complexity, from the compact single zinc finger to the many-metal core of metallothionein.
In all the explored scenarios, the model learns to correctly represent ions and their interaction with the environment. The proposed approach provides a way of teaching an established MLIP or MLCG model a new element of the periodic table or a new bead type rather than rebuilding it from scratch: a small and parameter-efficient protocol that paves the way to extending transferable MLCG models to metalloproteins and, more generally, to any chemistry left out of the original training set.

\subsection{ALoRA fine-tuning strategy}\label{sec:res_strategy}

Our strategy departs from established fine-tuning practice in two respects: \emph{where} the adapted parameters are inserted in the GNN, and \emph{how} the adaptation is made specific to the chemical environment.

Fine-tuning of atomistic MLIPs has typically targeted the layers closest to the readout~\cite{kaur2025data,radova2025fine}, on the assumption that the learned representations are broadly correct and that only their mapping to the energy needs correcting. In the MLCG setting the training signal is the CG force rather than an energy, and this changes where an adaptation has maximal leverage. Two complementary analyses (Sec.~\ref{subsec:svd}) point to the same layer. A singular-value decomposition (SVD) of every dense layer of the pre-trained model shows that the first dense layer following the RBF expansion inside the continuous-filter convolution (\texttt{filter.0}) has a far smaller effective rank than any other layer, leaving directions associated with negligible singular values into which a low-rank correction can be written (see Tab.~\ref{tab:effective-rank}). The structure of force-matching training points there as well: since forces are obtained by differentiating the energy with respect to the coordinates, the layer closest to the input is the one entering the predicted force most directly, and the usual argument for adapting the readout applies to energy matching rather than force matching (Sec.~\ref{subsec:svd}). Among the \texttt{filter.0} layers of the four interaction, we adapt the one in the first block, which bounds the range over which the new chemistry can act to a single message-passing cutoff, consistent with the local character of the fine-tuning data (Sec.~\ref{subsec:alora}). To validate these heuristics, we benchmark them against readout-layer adaptation in the following sections.

The second departure concerns how the correction is made chemically specific. Instead of adapting a shared set of weights, the update depends on the pair of atoms (or CG ``beads'') involved in each message-passing step: within the continuous-filter convolution~\cite{schutt2018schnet} a LoRA component identifies which species participate in a given message and, on that basis, selects a dedicated set of weights. A rank-one correction per pair proved sufficient, consistent with the spectral analysis of the unperturbed layers, and confirmed by a sweep over the rank (Sec.~\ref{subsec:sweeps}).

This pair-specific construction has a key consequence for \textit{continual learning}, the setting in which a model must acquire new tasks or data without degrading its performance on those learned previously. When a new bead type is introduced, indeed, the number of added weights grows proportionally to the number of already existing types, but these weights are activated only when the new species is actually present in the input. Portions of a molecular graph composed exclusively of previously known types leave the adaptation inert, using the original unchanged representation.

\begin{figure}[H]
    \centering
    \includegraphics[width=\linewidth]{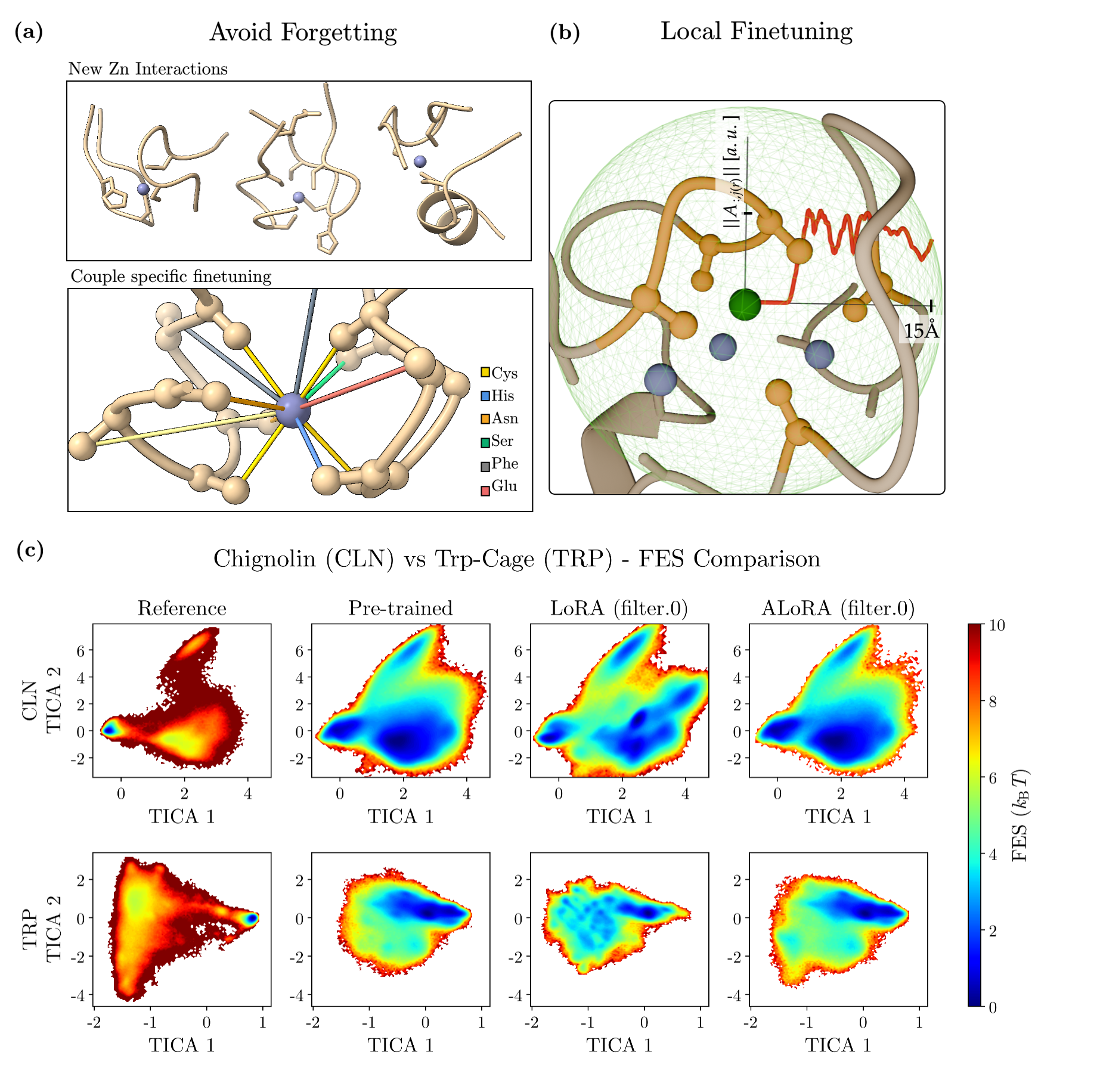}
    \caption{\textbf{Atom-aware, pair-specific LoRA fine-tuning on a Zn metal-site dataset.}\\
    \textbf{(a)}, %
    \emph{Top:} representative all-atom structures of Zn metal sites used in the fine-tuning dataset. The Zn cation is shown in purple and the heavy atoms of the first-shell coordinating residues in yellow licorice. \emph{Bottom:} schematic representation of the pair-specific fine-tuning: rather than updating a shared set of weights, each Zn-containing bead pair encountered during message passing is assigned its own LoRA weights (bonds colored by the partner bead type: Cys, His, Asn, Ser, Phe, Glu). Because these weights are indexed by bead-type pair, an input containing no Zn selects no adapted index and the network evaluates the pre-trained model exactly.
    \textbf{(b)}, %
    The adaptation is inserted in the first dense layer following the RBF expansion of the first interaction block (the continuous-filter convolution within the radial aggregation), so the range of the correction is bounded structurally by the receptive field of that block. The green wireframe marks the receptive sphere around a central Zn bead (green). The red trace is the norm-modulated RBF response $\Vert A_{:,j}\Vert\,\phi_j(r)$ (see Sec.~\ref{subsec:alora}) learned for the \textit{Zn-Cys} pair, i.e.\ the continuous-distance view of the pair-specific LoRA column norms.
    \textbf{(c)},
    Two-dimensional FES in the space of the two slowest TICA components (TICA~1, TICA~2) for \emph{Top:} Chignolin (CLN) and \emph{Bottom:} Trp-cage (TRP). Columns compare four force fields: the all-atom reference (\emph{Reference}), the pre-trained CG force field (\emph{Pre-trained}), standard pair-agnostic LoRA on the same first dense layer (\emph{LoRA on filter.0}) and ALoRA on the first dense layer (\emph{ALoRA on filter.0}). All the adapted models have rank $r=1$ and were trained on the same zinc data. Each CG surface is computed from 90 (CLN) or 70 (TRP) independent simulations. Free energy is expressed in $k_\mathrm{B}T$, and values above $10\,k_\mathrm{B}T$ are clipped. ALoRA and pre-trained forces matches and are reported in Tab.~\ref{tab:force-equivalence} along with the two other fine-tuning approaches, so its surfaces differ from the pre-trained ones only by sampling. In Fig.~\ref{fig:full-forgetting}, ALoRA is compared against both standard LoRA variants.}
    \label{fig:forgetting}
\end{figure}

\subsection{Extending the transferable MLCG protein model to metalloproteins}

The recently proposed transferable MLCG protein model~\cite{charron2025navigating} accounts only for standard amino-acid residues. Proteins in their biological contexts, however, encompass a far broader and more heterogeneous chemical environment. In this work, we focus on modeling the interactions of proteins with metal ions, specifically with zinc ions.

Although metal ions are present in approximately one third of deposited PDB structures~\cite{zheng2008data}, they are rarely modeled explicitly in computational biology simulations. This omission stems from a multi-level problem. On one hand, the $d$- and $f$-valence electrons of metal ions require careful treatment at the electronic-structure level, necessitating computationally demanding quantum-mechanical (QM) calculations. Such approaches are feasible only for systems of very moderate size and for short simulation timescales, making them impractical for metalloproteins~\cite{li2017metal}. QM/MM methods and polarizable force fields offer an intermediate compromise, yet the timescales they can access allow only a limited portion of the configurational space of metalloproteins to be explored~\cite{sameera2012transition,lemkul2016empirical}. On the other hand, using standard empirical force fields can grant access to a larger exploration of metalloprotein configurational landscapes, but doing so requires an accurate reparametrization of metal-ion parameters from \textit{ab-initio} calculations or experimental properties~\cite{zhang2024molecular,sagresti2025simulating}.

CG models of metalloproteins could, in principle, unlock new insights into how this family of proteins folds, behaves, and interacts. Only a few CG metalloprotein models have been reported in the literature, and metal ions have typically been handled either through a bonded, system-specific model~\cite{araya2025allosteric} or by omitting the ion and collapsing its charge onto neighboring side chains~\cite{nde2023experiment}. To our knowledge, the SIRAH force field is the only CG force field to treat metal ions explicitly, using Lennard-Jones-like parameters tuned to reproduce experimental PDB structures~\cite{klein2020coarse,garay2021sirah}. Here, we show that an explicit, non-bonded interaction potential for metal ions can be learned within the MLCG force field framework.

To adapt MLCG to include zinc ions, we assembled a dataset comprising atomistic simulations of 125 Zn(II) metal sites in which the zinc cation coordinates with either cysteine (\textit{Cys}) or histidine (\textit{His}) residues, a motif that represents roughly 70\% of all physiologically relevant zinc(II) sites deposited in the Protein Data Bank~\cite{macchiagodena2019upgrading}. The interactions between the zinc cation and these residues in the atomistic force field are described using dedicated, \textit{ad-hoc} parameters, as detailed in Sec.~\ref{subsec:md}. In constructing this dataset (see Fig.~\ref{fig:forgetting}a), no constraints were imposed on the coordination geometry: one hundred mononuclear zinc sites were selected at random regardless of their specific geometry, together with all twenty-five available multinuclear zinc sites, to expose the model to a broad and unbiased range of local coordination environments. Each site was simulated as an independent 100~ns trajectory (Sec.~\ref{subsec:md}), for an aggregate sampling of 12.5~$\mu$s across the 125 sites, sampled every 20~ps to yield 5{,}000 configurations per site from which a total of 625{,}000 configurations were retained for training. This corresponds to roughly 5\% of the pre-training dataset.

A defining feature of this dataset is its limited spatial extent: each metal site comprises only a few hundred atoms and carries little or no information about the secondary or tertiary structure of the surrounding protein. This is reflected in the secondary-structure composition of the metal sites, which are overwhelmingly disordered: $82.5\%$ of residues are assigned to coil, with only $12.7\%$ in $\alpha$-helix and $0.6\%$ in $\beta$-sheet.
Consequently, the secondary and tertiary structural knowledge cannot be re-learned from the fine-tuning data and must instead be retained from the foundational model.
This setting places a stringent requirement of locality (see Fig.~\ref{fig:forgetting}b) on the fine-tuning procedure, and it is what makes our approach is an ``extension'' of the original model. The adaptation must supply what is genuinely new (the metal couplings) while leaving intact everything the fine-tuning data could not teach (the protein physics).
After mapping the atomistic coordinates and forces onto the CG representation (Sec.~\ref{subsec:chap_mlcg}), we extend the transferable MLCG protein model~\cite{charron2025navigating} to the CG metal-site dataset using ALoRA, as detailed in Sec.~\ref{subsec:alora}.

\subsection{Preservation of the pre-trained model}\label{sec:res_forgetting}

The adapted model preserves the physics of the pre-trained model by construction. Each adapter is indexed by the bead-type pair $p_{ij}$ of the edge on which it acts, and adapters exist only for pairs containing Zn. A configuration without Zn therefore selects no adapted index and %
the weights of the model are left unperturbed, the appended embedding row is never read, and the network evaluates exactly the pre-trained energy and forces (see Eq.~\ref{eq:pair_lora_weight}). This is not an empirical observation but an inherent feature of our strategy that ensures no forgetting.

Near the metal the situation is deliberately different. Beads within the receptive field of the adapted block acquire modified features (see Fig.~\ref{fig:forgetting}a) that propagate through the three subsequent, unadapted interaction blocks, so amino-acid pairs close to the site are not described identically to the pre-trained model. This is the mechanism by which the ion reorganizes its local environment, and its range is bounded by that receptive field.

We report the consistency check in Fig.~\ref{fig:forgetting}c and Fig.~\ref{fig:full-forgetting} for two metal-free proteins previously used to benchmark the pre-trained model, chignolin (PDB: 2RVD) and TRPcage (PDB: 2JOF). After fine-tuning, we perform Langevin dynamics for each protein and compute free-energy landscapes along the same two reaction coordinates as in the original MLCG publication~\cite{charron2025navigating}. The pre-trained and ALoRA free energy surfaces are indistinguishable as expected.
To place this result in context, we repeated the procedure with a standard (pair-agnostic) LoRA, applied to the same first dense layer, with the same rank, and trained on the same dataset. Throughout this work we distinguish this control experiment from a second one, \emph{output-layer LoRA}, in which a standard LoRA is applied to the second-to-last hidden layer of the readout MLP, immediately before the readout energy node. The two are used to isolate different questions: the former, the role of pair conditioning, the latter the role of insertion depth. With shared LoRA, the essential physics of the two metal-free systems is qualitatively retained, where the folding and unfolding basins remain in place. However, the free-energy landscapes are measurably perturbed relative to the pre-trained model (Fig.~\ref{fig:forgetting}c), because a shared correction acts on every edge and can shift the relative stabilities of interactions it was never trained to modify. This is the fundamental distinction between mitigating forgetting and removing it: low rank makes the perturbation small, whereas pair conditioning makes it zero.

\begin{figure}[H]
  \centering
  \includegraphics[width=0.9\textwidth]{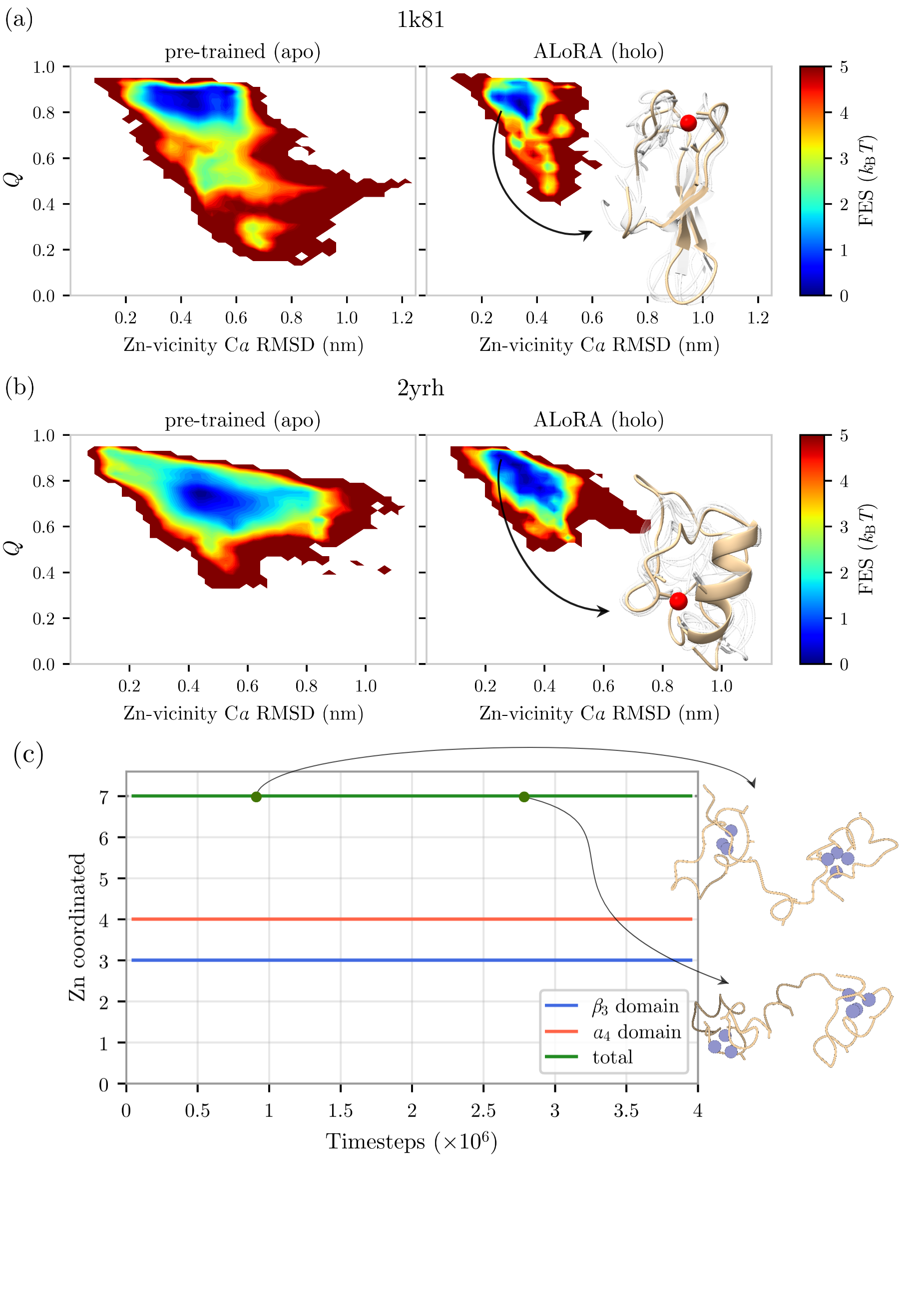}
  \caption{\textbf{Free-energy surfaces and metal coordination for relevant metalloproteins.}\label{fig:fes_overview}
    \textbf{(a)},
    Free-energy surface (FES) of the \textit{Cys}$_4$-first coordination shell zinc-finger protein 1K81 projected onto the C$_\alpha$ RMSD of the zinc-vicinity subset and the fraction of native contacts~$Q$ (Sec.~\ref{subsec:traj_an}).
    Left: apo simulation with the pre-trained coarse-grained force field in the absence of zinc.
    Right: holo simulation with the fine-tuned model. The population concentrates in a lower RMSD and higher-$Q$ minimum region consistent with the crystallographic holo-structure (representative conformation shown as inset, Zn in red). Surfaces are computed over the replicas that retained the holo state (Tab.~\ref{tab:holo-retention}).
    \textbf{(b)},
    Same analysis for the \textit{Cys}$_2$\textit{His}$_2$-first coordination shell zinc-finger protein 2YRH.
    \textbf{(c)},
    Number of Zn ions coordinated over a coarse-grained trajectory of MT2 for the $\beta$-domain cysteines ($\beta_3$ Cys, blue), the $\alpha$-domain cysteines ($\alpha_4$ Cys, coral) and the full set (All Cys, green). Solid lines are means, shaded regions and error bars denote $\pm 1$ standard deviation computed over 10 trajectories, and the green line marks the ideal total count of 7. The fine-tuned model recovers the correct partitioning ($3+4=7$) and maintains stable Zn coordination throughout the simulation. \emph{Right:} representative CG snapshots of MT2 sampled along the trajectory.}
\end{figure}

\subsection{Learning zinc interactions}
Having established that the adaptation does not affect what was pre-learned, we now ask what it adds. To test the extended model we simulated zinc metalloproteins absent from both pre-training and ALoRA training sets, organized as a sequence of increasing system complexity: from different coordination chemistry, to larger systems and finally to multinuclear metalloproteins.

Before turning to the individual systems, we summarize the outcome quantitatively. Tab.~\ref{tab:holo-retention} reports, for every benchmark system, the fraction of independent simulation replicas in which the zinc remained coordinated to its site throughout the trajectory. We compare ALoRA with the output-layer LoRA baseline trained on the same dataset. ALoRA retains the metal in 155 of 164 replicas (94\%), whereas the output-layer adaptation retains it only in 3 of 164 (2\%). This difference holds for every analyzed system.
Given two collective variables (CVs), a free-energy surface can in principle be computed from the combined statistics of all MD trajectories. To make the comparison more informative, however, we compute separate free-energy surfaces for simulations with the Zn ion (holo) and without it (apo).
Results are reported in Fig.~\ref{fig:fes_all}, where the panel subtitles indicate whether each surface was computed from holo or apo simulations. We stress that for the output-layer control model, only 3 simulations retain the ion.

We first considered members of the zinc-finger protein (ZFP) family, the most abundant class of zinc-binding proteins in humans~\cite{andreini2006counting}. The most recurrent first coordination shells in ZFPs are \textit{Cys}$_4$ and \textit{Cys}$_2$\textit{His}$_2$, although the less frequent \textit{Cys}$_3$\textit{His}$_1$ and \textit{Cys}$_1$\textit{His}$_3$ shells are also observed~\cite{cassandri2017zinc}.
We focus on two representative systems covering the most abundant zinc finger motifs: the \textit{Cys}$_4$-coordinated ZFP 1K81 and the \textit{Cys}$_2$\textit{His}$_2$-coordinated ZFP 2YRH. For each, we compare the apo protein simulated with the pre-trained model against the holo protein simulated with the ALoRA fine-tuned model (Fig.~\ref{fig:fes_overview}a,b). The same comparison for the remaining systems is reported in the SI (Fig.~\ref{fig:fes_all})
For ZFP 1K81, Fig.~\ref{fig:fes_overview}a shows that the most populated state (identified as the lowest free energy minimum ensemble of configurations) corresponds to a high fraction of native contacts $Q$, in both models (pre-trained and ALoRA), indicating that they both reproduce the overall secondary structure. However, in terms of the C$_\alpha$ RMSD in the proximity of the zinc site, the fine-tuned model concentrates the population of this state much closer to the crystallographic holo structure.
The results for the \textit{Cys}$_2$\textit{His}$_2$-coordinated ZFP 2YRH (Fig.~\ref{fig:fes_overview}b) present the same pattern: with zinc present, the two $\beta$-strands (residues 11--13 and 18--20) are significantly more stable, and the non-native helical turn that the apo protein forms between them (residues 14--17) disappears (Fig.~\ref{fig:multi_dssp}d). The C-terminal half of the $\alpha$-helix (residues 26--31) is, however, less helical with ALoRA than in the crystal.
The two zinc fingers respond differently to the metal because their local structure is coupled differently to the zinc cage (Fig.~\ref{fig:zn_cage}). With ALoRA, the root mean squared deviation (RMSD) of the six C$_\beta$--C$_\beta$ distances between the four ligands from their crystal values drops from 6.3 to 2.8~\AA{} in 1K81 and from 6.4 to 2.7~\AA{} in 2YRH, indicating that the cage closes in both.
Extending to a \textit{Cys}$_3$\textit{His}$_1$-coordinated ZFP (2EPC), comparable in length to 1K81 and 2YRH, the fine-tuned model again improves on the pre-trained one, although more modestly, as the pre-trained model already provides a reasonable description of the apo protein (Fig.~\ref{fig:fes_all}c).

7SEK is a longer ZFP ($\approx$80 residues) containing a substantial disordered segment and two distinct metal sites (\textit{Cys}$_4$ and \textit{Cys}$_2$\textit{His}$_2$). Here, the ensemble from the lowest free-energy basin of the ALoRA fine-tuned model reproduces the crystallographic structure of the two metal sites much more closely than the pre-trained model, which struggles to keep these metal sites compacted without the zinc ion (Fig.~\ref{fig:fes_all}f), shifting toward lower RMSD and higher $Q$ relative to the pre-trained model.
Noteworthy, in the ALoRA model the zinc ion remain 100\% coordinated in all the simulations for the \textit{Cys}$_4$ site and in 90\% of them for the \textit{Cys}$_2$\textit{His}$_2$) (Tab.~\ref{tab:holo-retention}).

The R6 human insulin hexamer (1AI0) consists of two trimers associating through $\alpha$-helix interactions, with the three monomers of each trimer held together by a single zinc cation in a \textit{His}$_3$ first coordination shell contributed by one histidine per monomer. The holo trimer with the fine-tuned model exhibits a single, well-defined basin at low RMSD and high $Q$ (Fig.~\ref{fig:fes_all}d), whereas the apo structure under the pre-trained model lacks the zinc-mediated bridge and drifts to higher RMSD values.
A further test on a $\beta$-carbonic anhydrase ($\beta$-CA; 5BQ1), a $\sim$200-residue enzyme catalyzing the reversible hydration of CO$_2$ to HCO$_3^-$ at its zinc active site~\cite{aggarwal2015carbon}, probes a system size an order of magnitude above the fragments structures in the fine-tuning dataset. In the simulations that retain the ion (Tab.~\ref{tab:holo-retention}), the RMSD remains $\leq 0.5$~nm from the crystal structure and $Q \geq 0.7$ throughout (Fig.~\ref{fig:fes_all}e). These observations are consistent with the dual role played by Zn(II) in this class of enzymes, as both catalytic center~\cite{aggarwal2015carbon} and structural element stabilizing the surrounding fold.

As a final and most demanding test we considered human metallothionein 2 (MT2), an elusive metalloprotein central to the homeostasis of toxic metals and the storage of essential ones~\cite{duncan2006metal}. In its apo form, MT2 is an intrinsically disordered protein with no experimental structures available~\cite{krezel2021bioinorganic}. In its holo form it coordinates seven metal ions distributed across the $\beta_3$ and $\alpha_4$ domains, which bind three and four ions respectively~\cite{blindauer2010metallothioneins}. Because its configurational landscape is complex and difficult to probe experimentally, computational modeling offers a valuable route to characterize its metallation pathways~\cite{chen2014metal,morita2021structural}.
Starting from an AlphaFold3-predicted holo structure~\cite{abramson2024accurate}, MT2 simulated with the ALoRA fine-tuned model keeps all seven ions bound, with the expected $3+4$ partitioning between the $\beta_3$ and $\alpha_4$ domains, in every replica (Fig.~\ref{fig:fes_overview}c). The two standard-LoRA control models retain only $0.7\pm1.0$ (same layer) and $2.3\pm1.6$ (readout layer) of the seven ions (Fig.~\ref{fig:mt2_baselines}). Here, for retention we counted how many ions remain bound to the protein. The coordination number~\cite{white2014efficient} instead measures how complete each site remains. By the latter stricter criterion (Sec.~\ref{subsec:traj_an}), the sites are also preserved: the number of cysteines coordinated to each zinc is unchanged in the $\alpha_4$ domain and drops by only about 0.4 in the $\beta_3$ domain relative to the predicted holo structure (Fig.~\ref{fig:mt2_zncoord}).
This is the strongest test of the pair-conditioned construction, since this require both Zn--Cys and Zn--Zn couplings to be simultaneously correct at close range.

\subsection{Interpreting the adapter response}\label{sec:res_interp}

Because the pair-conditioned correction acts on the filter applied to the RBF-expanded edge features, the norm-modulated RBF response %
for each bead pair $(i,j)$ can be extracted after fine-tuning and inspected directly (Fig.~\ref{fig:lora_onset_vs_prior}). Such quantity is a distance-resolved map of where the adapter places its weight for a given pair, computed from the %
matrix of each single LoRA active adapter. It is \emph{not} a \emph{pair potential}, since the interaction passes through the following MLP layers, the convolution, and three further unadapted interaction blocks. In other words, the many-body aggregation of Eq.~\eqref{eq:cfconv} has no two-body reduction.

However, a clear trend emerges from the modulation of the RBFs: the response rises at shorter distance for the Cys--Zn pair than for the His--Zn pair. At our CG resolution the side chain is mapped onto the C$_\beta$ atom, so the mean Zn--C$_\beta$ distance can be computed directly from the mapped atomistic fine-tuning data. The first-shell minima sit at $3.3$~\AA{} for Cys and $3.6$~\AA{} for His, matching the ordering of the learned responses. The onsets of Fig.~\ref{fig:lora_onset_vs_prior} separate along the same lines: backbone beads and the C$_\beta$ of Cys and His activate at short range, while every other residue type activates well beyond coordination distance. The adapter has therefore learned, from forces alone, that zinc mainly interacts with cysteine and histidine and weakly with the remaining side chains.
Remarkably such distinction was not encoded anywhere: the two pairs differ only in their index into the adapter, and everything that separates them is learned by the network.

Both Cys--Zn and His--Zn responses nonetheless begin to rise well inside these contact distances, and the shift is systematic. Fig.~\ref{fig:lora_onset_vs_prior} plots the onset of all pairs of beads involving zinc against the excluded-volume radius $\sigma_{\mathrm{Zn}-X}$ of the repulsive prior energy term (Sec.~\ref{subsec:prior}): the two are strongly correlated (Pearson $r = 0.94$), and every response turns on inside its own prior radius by a nearly constant $0.77 \pm 0.16$~\AA{} (Zn--Cys at 1.80~\AA, Zn--His at 2.16~\AA, matching the ~0.3~\AA{} difference in coordination distance between these two residues seen in the atomistic dataset). The adapter therefore switches on precisely where the shallow part of the excluded-volume prior begins to dominate and must be counteracted to recover a physically reasonable coordination shell.

The coordination shell that emerges from the simulations of the CG fine tuned model can be compared directly with the atomistic data (Fig.~\ref{fig:zn_cb}). ALoRA places the Cys C$_\beta$ 3.6~\AA{} from the Zn, 0.3~\AA{} further than in the atomistic reference, with a shoulder at $\simeq$~4.2~\AA{} showing a slight loosening of the coordination shell.
For His, the atomistic Zn--C$_\beta$ distance distribution is bimodal, reflecting which ring nitrogen coordinates the metal: binding through N$\delta_1$, two bonds from C$_\beta$, places C$_\beta$ at $\sim$3.6~\AA{} from the zinc, whereas binding through N$\varepsilon_2$, on the far side of the imidazole ring, places it at $\sim$5.4~\AA{}.
The adapted model recovers both distances (Fig.~\ref{fig:zn_cb}).

\section{Discussion}\label{sec:discussions}

We have introduced a parameter-efficient scheme for injecting new chemical species into a foundation machine-learned force field, and used it to extend the transferable MLCG protein model~\cite{charron2025navigating}, trained exclusively on metal-free proteins, to describe the interactions with zinc ions.
Rather than appending an adaptation block to the output, we act on the first dense layer following the RBF expansion in the continuous-filter convolution of the SchNet architecture~\cite{schutt2018schnet}, applying an atom-pair-specific low-rank correction activated only when the new atom type is present. The construction is not specific to the chosen SchNet architecture and requires only two general structural features of the host GNN to hold: node identity needs to be a discrete index into an embedding table, and a radial-basis expansion of interatomic distances is required to precede the first learned filter. Here, we demonstrate this approach on a single species and a single architecture, and we regard its extension to further species and architectures as a natural next step.

The fine-tuned model reproduces chemistry that was not encoded by hand. The learned pair-resolved responses (Fig.~\ref{fig:lora_onset_vs_prior}) separate cysteine from histidine coordination, placing the Cys--Zn interaction at shorter range in accordance with the shorter Zn--C$_\beta$ distance of cysteine. What is notable is not that the correct distance is recovered but that the \emph{bead specificity} is representable at all, since, in the unadapted architecture, a single filter network carries the distance dependence of every pair simultaneously (Sec.~\ref{subsec:mlcg}) and no amount of training could separate the two without reshaping every amino-acid pair as well.

The distinctive feature of the approach is that a new chemical species is added without disturbing those already learned. Because the correction is indexed by the interacting pair, it is completely silent in regions built only from previously known types, so the interactions of the foundation model are preserved by construction rather than by regularization. A stark example is provided by the free-energy surfaces of protein benchmarks for the pre-trained models (chignolin and Trp-cage): after fine-tuning they are not merely similar to the pre-trained ones but identical (Sec.~\ref{sec:res_forgetting}).
To extend a foundation model to a broader chemical class (e.g. a drug bound to its protein target) this exactness matters: the value of the pre-trained model lies in what it already knows, and an adaptation that trades some of it away for new capability is buying the extension on credit. That the adapted model performs well on zinc systems while provably retaining everything it had learned also supports reading the transferable protein MLCG model~\cite{charron2025navigating} as a genuine foundation model, in a second sense, complementary to the transferability already demonstrated: its representations are not only broad but extensible.

More generally, our results argue against the customary practice of adapting a foundation model only at its output, and align with recent fine-tuning strategies~\cite{wang2025elora,tompa2026fine} tailored to act also on the representations. The most effective insertion point depends on both the architecture and the training objective and is best identified before any modification is made. Two analyses guided our choice: an SVD of all dense layers (Sec.~\ref{subsec:svd}), which identified the post-RBF filter layers as those with the smallest effective rank and set the scale of the rank perturbation, and the structure of the gradient flow in force-matching training (Fig.~\ref{fig:abstract}d), which suggests that a perturbation to the earliest layer reaches a force-matching loss as directly as one to the final layer would reach an energy-matching loss. A physical assumption (locality) and chemical specificity (a per-pair, low-rank correction) then keep the intervention minimal yet expressive.

Limitations persist and point to natural extensions. The fine-tuning data were generated with dedicated empirical force fields, so the learned potential inherits the accuracy of that reference rather than that of a first-principles treatment.

It is also worth noting that, although each pair adapter is genuinely low-rank, the total number of trainable parameters grows with the number of existing bead types, since a correction is created for every new interacting pair, and can therefore exceed that of classical LoRA.
This is counterbalanced by the specificity of the construction: each pair is corrected on its own and only when present in a training target. An $L_2$ penalty keeps every correction small, and the zero initialization of the matrices of the low rank decomposition adds an implicit bias towards small-norm solutions~\cite{kim2025lora}.

In general, our results suggest that large molecular foundation models do not need to be static objects whose chemical vocabulary is fixed at pre-training. Instead, they can be extended incrementally: new chemistry is added in a modular fashion, previously learned interactions remain unchanged by construction, and each extension adds computational cost only where the new species is present. The same mechanism that is used for zinc can be extended to other metals, cofactors, ligands, and ultimately drug--protein interactions, offering a route to grow biomolecular MLCG models one chemical species at a time.

\section{Methods}\label{sec:methods}

\subsection{All atom MD for dataset construction}\label{subsec:md}
Structures of zinc metal sites were retrieved from MetalPDB~\cite{putignano2018metalpdb}, from which 125 sites coordinated by either cysteine (\textit{Cys}) or histidine (\textit{His}) residues in the first coordination shell were selected. Of these, 100 were mononuclear sites and 25 were multinuclear sites (10 dinuclear, 14 trinuclear, and 1 tetranuclear). Every protein chain segment within the structures was capped to properly mimic intra-chain behavior. The full list of metal site entries used in this study is provided in Tab.~\ref{tab:zn-pdb-entries}.

The systems were prepared and solvated in TIP3P water~\cite{jorgensen1983comparison} using AmberTools24~\cite{case2023ambertools}. The AMBER ff99SB-ILDN force field~\cite{lindorff2010improved} was used for amino acids, consistent with the level of theory employed for the pre-trained foundation model~\cite{charron2025navigating}. Refined parameters for Zn(II) coordinated by \textit{His} and \textit{Cys} residues were derived following the approach of Macchiagodena et al.~\cite{macchiagodena2019upgrading} within the AMBER force field framework. New atom types were defined for the sulfur atom (SZ) of the deprotonated \textit{Cys} residue upon coordination to Zn(II), and for the nitrogen atom of the coordinating histidine (NDZ or NEZ, depending on whether the residue is $\delta$- or $\epsilon$-protonated). The partial charges and Lennard-Jones parameters of these atom types were reparametrized against DFT calculations to reproduce experimentally observed mean coordination distances.

All structures were first minimized for 10,000 cycles. The systems were then heated to 300 K over 1.2 ns in the NVT ensemble, with all non-water atoms restrained, followed by 1 ns of unrestrained NVT equilibration and a subsequent 1 ns of NpT equilibration at 1 atm. The average equilibrated volume from the final equilibration phase was used to fix the box dimensions for the production run. Production simulations were performed for 100 ns per site using Langevin dynamics with friction constant set to 1 ps$^{-1}$, with coordinates and forces recorded every 10 ps (strided twice to build the dataset). All minimization, heating, equilibration, and production steps were carried out with OpenMM~\cite{eastman2023openmm} using periodic boundary conditions and using PME~\cite{essmann1995smooth} to treat long-range interactions with a 10 \AA{} cutoff and all hydrogen bonds constrained.

\subsection{MLCG}\label{subsec:chap_mlcg}
\subsubsection{Mapping and prior energy}\label{subsec:prior}
 First, a mapping $\mathcal{M}_C$ must be chosen as a linear transformation of the atomistic configurations $\mathbf{r} \in \mathbb{R}^{3n}$ into CG coordinates $\mathbf{R} \in \mathbb{R}^{3N}$, with $N < n$. Consistent with what was done for the MLCG foundation model~\cite{charron2025navigating}, a 5-bead resolution slice mapping was applied. Each amino acid was represented only by its corresponding backbone N, C$_\alpha$, C$_\beta$ (except for \textit{Gly}), C, and O. For the zinc ion, the atomistic Zn coordinates were mapped onto the corresponding Zn CG bead. \\
The effective CG potential $U^{CG}(\mathbf{R})$ for a molecular system is then reformulated as the sum of a physically motivated prior term $U^{CG}_{\text{prior}}(\mathbf{R})$ and a machine-learned potential $U^{CG}_{NN}(\mathbf{R})$,
\begin{equation}\label{eq:energy-deco}
     U^{CG}(\mathbf{R}) = U^{CG}_{\text{prior}}(\mathbf{R}) + U^{CG}_{NN}(\mathbf{R}).
\end{equation}
The prior energy term $U^{CG}_{\text{prior}}(\mathbf{R})$ is further decomposed as
\begin{equation}
    U^{CG}_{\text{prior}}(\mathbf{R}) = U_{\text{bonds}}(\mathbf{R}) + U_{\text{angles}}(\mathbf{R}) + U_{\text{dihedrals}}(\mathbf{R}) + U_{\text{repulsion}}(\mathbf{R})
\end{equation}
as in previous work~\cite{wang2019machine,husic2020coarse}. The terms in $U^{CG}_{\text{prior}}(\mathbf{R})$ concerning only the amino acid interactions were taken directly from the foundation model~\cite{charron2025navigating}, while extra prior terms were added to account for the newly added types. The non-bonded repulsion between the Zn cation and a bead of type X is
\begin{equation}
    U^{CG}_{\text{rep}}(r; Zn-X) = \left(\sigma_{\mathrm{Zn}-X}/r\right)^6.
\end{equation}
With r the distance between Zn and bead of type X and the 25 values of $\sigma_{\mathrm{Zn}-X}$ listed in Tab.~\ref{tab:prior-sigma}

\subsubsection{CGSchNet}\label{subsec:mlcg}
Following the original SchNet formulation~\cite{schutt2018schnet}, the molecule is
represented \emph{atom-wise}: at every stage the CG molecular graph carries a tuple of features
$X^{t}=(\mathbf{x}^{t}_1,\dots,\mathbf{x}^{t}_N)$, one vector $\mathbf{x}^{t}_i\in\mathbb{R}^{H}$
per bead. This representation is initialized with an embedding that depends solely on the bead type,
\begin{equation}\label{eq:embedding}
    \mathbf{x}^{0}_i=\text{Emb}(z_i),\qquad z_i\in\{1,\dots,T\},
\end{equation}
a learnable lookup table over the $T$ bead types, randomly initialized and optimized during training. The chemical identity is injected here and only here. Downstream, it survives only as the numerical content of these vectors. All geometric information is carried instead by the interbead distances $r_{ij}=\lVert\mathbf{R}_i-\mathbf{R}_j\rVert$, expanded on $M$ radial basis functions into the edge features
\begin{equation}\label{eq:rbf}
    \mathbf{E}_{ij}=\big(\phi_1(r_{ij}),\dots,\phi_M(r_{ij})\big)\in\mathbb{R}^{M}.
\end{equation}

The representation is refined by $L$ interaction blocks, each updating it through a residual connection,
\begin{equation}\label{eq:residual}
    \mathbf{x}^{t}_i = \mathbf{x}^{t-1}_i + \Delta\mathbf{x}^{t}_i,\qquad t=1,\dots,L.
\end{equation}
Two building blocks alternate inside each interaction, exactly as in SchNet. \emph{Atom-wise layers} are dense layers applied separately to each bead, $\mathbf{x}^{t}_i\mapsto \mathbf{W}^{t}\mathbf{x}^{t}_i+\mathbf{b}^{t}$. They recombine feature maps and, since their weights are shared across all beads, remain agnostic to which bead they act on. The geometric, interatomic information is injected instead by the \emph{continuous-filter convolution} $\text{CFConv}^{t}$, which convolves the neighboring features with a distance-dependent filter and applies the atom-wise layers before
($\mathbf{W}^{t}_{1}$) and after ($\mathbf{W}^{t}_{2}$, $\mathbf{W}^{t}_{\mathrm{out}}$) the
convolution,
\begin{equation}\label{eq:cfconv}
    \Delta\mathbf{x}^{t}_i
    = \mathbf{W}^{t}_{\mathrm{out}}\,
      \sigma\!\Big(\mathbf{W}^{t}_{2}\!\!\sum_{j\in\mathcal{N}(i)}
      \mathbf{W}^{t}_{ij}\odot\big(\mathbf{W}^{t}_{1}\,\mathbf{x}^{t-1}_j\big)\Big),
\end{equation}
where $\odot$ is the element-wise (Hadamard) product and $\sigma$ the activation function.

To keep the energy rotationally invariant, the filter is a function of the interbead distance alone: the edge features $\mathbf{E}_{ij}$ are fed to the filter-generating network $\text{FiltMLP}^{t}$, whose first dense layer $W^{t}_{\mathrm{filt}}\in\mathbb{R}^{F\times M}$ ingests $\mathbf{E}_{ij}$ and whose output is smoothly damped to zero at the cutoff by an envelope
$f_{\mathrm{cut}}(r_{ij})$,
\begin{equation}\label{eq:filter}
    \mathbf{W}^{t}_{ij}=f_{\mathrm{cut}}(r_{ij})\,\text{FiltMLP}^{t}(\mathbf{E}_{ij})\in\mathbb{R}^{F}.
\end{equation}
The Hadamard product in Eq.~\eqref{eq:cfconv} requires $F=H$; in the model used here $H=F=128$ and $M=64$ (Sec.~\ref{subsec:trainsim}).
After the last block, an output MLP maps each bead feature to a scalar and the per-bead
contributions are summed into the machine-learned energy,
\begin{equation}\label{eq:output}
    U^{CG}_{NN}(\mathbf{R}) = \sum_i \text{MLP}_{\mathrm{out}}(\mathbf{x}^{L}_i).
\end{equation}

Because $\text{FiltMLP}^{t}$ is a single network that takes only distances as input, an identical filter is
produced for every edge of a given length, and the shared atom-wise layers treat every bead
alike. The sole route by which the pair of chemical species can affect the convolution is the neighbor feature $\mathbf{x}^{t-1}_j$ that the filter multiplies element-wise in
Eq.~\eqref{eq:cfconv}. Chemical identity thus enters the entire network at a single point, the embedding of Eq.~\eqref{eq:embedding}. This design contributes to SchNet transferability across molecules, but it is also what obstructs the addition of a new bead type: the single filter-generating network carries the distance filter of \emph{all} pairs at once, so it cannot be taught the interactions of the Zn$^{2+}$ cation (or any novel bead type) without simultaneously reshaping those already learned for every amino-acid pair. This is the obstacle that the pair-aware low-rank adaptation introduced below is designed to remove.

\subsubsection{Force matching and loss function}\label{subsec:forcemat}
Following the framework of variational force-matching~\cite{izvekov2005multiscale,noid2008multiscale}, the model is trained by minimizing the force-matching loss
\begin{equation}\label{eq:force-matching}
    \chi^2 [\nabla_{\mathbf{R}} U^{CG}_{NN}(\mathbf{R}; \mathbf{\theta})] = \left\langle \left|\left| \mathcal{M}^{\Delta}_{\textbf{F}}(\mathbf{f}(\mathbf{r}))-(-\nabla_{\mathbf{R}} U^{CG}_{NN}(\mathbf{R}; \mathbf{\theta}))\right|\right|^2\right\rangle_{\mathbf{r}}
\end{equation}
with
\begin{equation}
    \mathcal{M}^{\Delta}_{\textbf{F}}(\mathbf{f}(\mathbf{r}))=\mathcal{M}_{\textbf{F}}(\mathbf{f}(\mathbf{r}))-(-\nabla_{\mathbf{R}}U^{CG}_{\text{prior}}(\mathbf{R})).
\end{equation}
where $\theta$ are the model parameters and $\mathcal{M}_{\textbf{F}}$ is a linear force map that projects the atomistic forces onto the CG forces. The parameters of the network are optimized against the CG-projected forces after removing the baseline forces arising from the prior force terms.

\subsection{Atom-pair-aware LoRA (ALoRA)}\label{subsec:alora}
ALoRA introduces a specificity in the way different bead pairs are processed within the continuous-filter convolution block. This is done by making the first dense layer of
the filter-generating network $\text{FiltMLP}^{t}$ explicitly dependent on the bead-type pair of the edge, while keeping the pre-trained weight frozen. This layer is the affine map $W^{t}_{\mathrm{filt}}\in\mathbb{R}^{F\times M}$ that ingests the $M$ edge features $\mathbf{E}_{ij}$ immediately after the RBF expansion (Eq.~\eqref{eq:rbf}) and maps them onto the $F$ first-layer hidden units. Assuming the novel interaction to be mainly local (within one message-passing cutoff), we alter only the first interaction block, $t=1$, although the procedure extends to any $t$.

A pair-conditioned low-rank correction is added to the frozen weight,
\begin{equation}
    \widetilde{W}^{t}_{\mathrm{filt}}(p_{ij})
    = W^{t}_{\mathrm{filt}}
    + \frac{\alpha}{r}\,B^{t}_{p_{ij}}\,A^{t}_{p_{ij}},
    \label{eq:pair_lora_weight}
\end{equation}
where $p_{ij}$ denotes the bead-type pair of edge $(i,j)$ and, for each pair index $p$,
$A^{t}_p\in\mathbb{R}^{r\times M}$ and $B^{t}_p\in\mathbb{R}^{F\times r}$ are trainable rank-$r$
factors ($r\ll\min(M,F)$) and $\alpha/r$ is a fixed scaling factor. Concretely, the first-layer
pre-activation on edge $(i,j)$ becomes
\begin{equation}
    \mathbf{h}^{t}_{ij}
    = W^{t}_{\mathrm{filt}}\,\mathbf{E}_{ij}
    + \frac{\alpha}{r}\,B^{t}_{p_{ij}}\!\left(A^{t}_{p_{ij}}\,\mathbf{E}_{ij}\right)
    + \mathbf{b}^{t}_{\mathrm{filt}},
    \label{eq:pair_lora_forward}
\end{equation}
so that $\text{FiltMLP}^{t}$ now yields a genuinely bead-pair-resolved filter $\mathbf{W}^{t}_{ij}$ (Eq.~\eqref{eq:filter}) in place of the single universal one shared across all edges. Only the low-rank factorization matrices $\{A^{t}_p,B^{t}_p\}$ are optimized. The pre-trained $W^{t}_{\mathrm{filt}}$, its bias $\mathbf{b}^{t}_{\mathrm{filt}}$, and all remaining SchNet parameters are frozen. Since $B^{t}_p$ is initialized to zero the correction vanishes at initialization, so fine-tuning starts exactly at the pre-trained weights and departs from them only as the adapters learn.

For any configuration whose bead types are all drawn from the pre-trained vocabulary, no edge carries an adapted pair index. Eq.~\eqref{eq:pair_lora_weight} then reduces to $\widetilde{W}^{t}_{\mathrm{filt}}=W^{t}_{\mathrm{filt}}$ for every edge, the appended embedding row of Eq.~\eqref{eq:embedding} is never read, and the forward and backward passes are identical to those of the pre-trained model. The adapted model therefore returns the pre-trained energy and forces exactly on all metal-free inputs, regardless of the values the adapters have taken. This is the formal content of the statement that forgetting is avoided rather than mitigated (Sec.~\ref{sec:res_forgetting}).

The same low-rank, pair-indexed mechanism (Eq.~\eqref{eq:pair_lora_weight}) is general and can be applied to any selected subset of interaction-block linear layers. It is applied here to the first dense layer of the filter network $\text{FiltMLP}^{1}$, due to its proximity to where the force-matching loss is evaluated.

\subsubsection{Training and simulation}\label{subsec:trainsim}
Training used the same SchNet hyperparameters as the pre-trained model of Ref.~\cite{charron2025navigating}: an embedding feature size of $H=128$, $F=128$ filters, $L=4$ interaction blocks, and $M=64$ exponential Gaussians~\cite{unke2019physnet} as radial basis functions with a 15~\AA{} cutoff.
The pre-trained embedding has $T=25$ bead types and Zn is added as the 26th. ALoRA instantiates adapters only for the pair indices involving the new type, i.e.\ Zn--$X$ and Zn--Zn, 26 per adapted layer. Each costs $r(M+F)$ parameters, $1\times(64+128)=192$ at the rank used here, so that together with the 128-dimensional Zn embedding the fine-tuned model has 5{,}120 trainable parameters, 1.6\% of the 324{,}480 parameters of the pre-trained network (Tab.~\ref{tab:training}). The scaling of Eq.~\eqref{eq:pair_lora_weight} is $\alpha/r$ with $\alpha=0.1$ and $r=1$, both selected by the sweeps of Sec.~\ref{subsec:sweeps}. The $B$ matrices were initialized to zero, the $A$ matrices with the LoRA proposed scheme~\cite{hu2022lora}, and the Zn embedding from a normal distribution centered at 0 with standard deviation 0.02.
The 5{,}000 frames of each site were split at random into 4{,}000 training and 1{,}000 validation frames, so that all 125 sites appear in both sets (500{,}000 and 125{,}000 frames respectively). It has to be noted that none of the test proteins is among the fine-tuning sites (Tab.~\ref{tab:seq-identity}).
Models were trained by minimizing the force-matching loss of Eq.~\eqref{eq:force-matching} with the AdamW optimizer~\cite{loshchilov2017decoupled} (learning rate $10^{-3}$, weight decay 0.01 on all trainable parameters, no learning-rate schedule), on shuffled batches of 64 frames per GPU on 8 NVIDIA GH200 GPUs (512 frames per step). Training ran for 200 epochs, and all simulations used the checkpoint after 100 epochs. One epoch took about 4.4~min.

Simulations on the benchmark and test systems were carried out with the open-source \texttt{mlcg} software~\cite{mlcg020}, running Langevin dynamics with an integration timestep of 4~fs and a friction coefficient of 1.0~ps$^{-1}$ at 300~K. Coordinates were saved every 80~fs, and all analyses use every tenth saved frame (0.8~ps). The zinc proteins were simulated for $2\times10^6$ steps (8~ns of CG time) and chignolin, Trp-cage and MT2 for $4\times10^6$ steps (16~ns). The apo simulations of the zinc proteins, with the pre-trained model and with ALoRA, start from the same configurations with the Zn removed. A summary of the benchmark and test systems and the corresponding simulation run lengths is given in Tab.~\ref{tab:test-systems}.

\subsubsection{Simulation analysis}\label{subsec:traj_an}

Two order parameters were used to characterize the zinc-binder simulations against the crystal-structure reference: the fraction of native contacts $Q$ and the RMSD of the zinc-binding site. Both were evaluated with the Python library MDTraj~\cite{mcgibbon2015mdtraj}.
The native-contact set $\mathcal{N}$ was defined once on the reference structure as all pairs of C$\alpha$ beads $(i,j)$ separated by at least three residues in sequence ($|i-j|\ge 3$) whose reference C$\alpha$--C$\alpha$ distance $r^{0}_{ij}$ does not exceed $0.8$~nm. For each frame, $Q$ was computed as a continuous (``soft'') fraction of native contacts following the switching function of Best, Hummer and Eaton~\cite{best2013native}, with $d_{ij}(t)$ the instantaneous C$\alpha$--C$\alpha$ distance, $N=|\mathcal{N}|$, $\beta = 10~\mathrm{nm}^{-1}$ and $\lambda = 1.5$.

To probe the zinc-coordination environment specifically, a local RMSD was computed over the subset $\mathcal{S}$ of C$\alpha$ beads lying within $1.0$~nm of any zinc ion in the reference structure (using the minimum C$\alpha$--Zn distance). This selection was determined once on the reference and kept identical for all models compared (pre-trained, ALoRA, and output-layer LoRA). For each frame, the selected C$\alpha$ subset was superimposed onto the reference by a rigid-body least-squares fit minimising the RMSD.

Both quantities were computed over replicas in which the zinc cation remained bound to its metal site for the entire trajectory. For the test systems in which no replica preserved the holo state with the standard LoRA models (\texttt{filter.0} and output-layer), the same quantities were computed with the apo trajectories instead. The corresponding counts for ALoRA and the two LoRA fine-tuned models are given in Tab.~\ref{tab:holo-retention}. The same two quantities were also evaluated along the apo trajectories generated with the pre-trained model on the corresponding metal-free proteins. In all cases, these served as the two coordinates of the two-dimensional free-energy surfaces presented above.

The deviation of the zinc cage is the RMS deviation of the six C$_\beta$--C$_\beta$ distances among the four ligands (1K81: Cys110, Cys113, Cys131, Cys134; 2YRH: Cys13, Cys16, His29, His33) from their crystal values. Since it can be defined without the Zn ion, it applies to the apo simulations as well (Fig.~\ref{fig:zn_cage}).

Secondary-structure content was assigned using the DSSP algorithm as implemented in MDTraj and averaged over replicas to give the per-residue propensities of Fig.~\ref{fig:multi_dssp}, with bands spanning $\pm1$ standard deviation across replicas.
The CG simulations of chignolin and Trp-cage were projected onto the two slowest TICA components of the reference of~\cite{charron2025navigating}, computed from all pairwise C$\alpha$ distances (excluding the first residue of Trp-cage), with the same projection for every model.

Zinc coordination in MT2 was followed with two quantities computed frame by frame. Each cysteine was represented by the centre of geometry of its five CG beads (N, C$_\alpha$, C$_\beta$, C, O), and a Zn--Cys contact was counted when this centre lay within 5~\AA of a Zn ion. The cysteines were split according to the domain organisation of human MT2 into the $\beta$ domain (Cys5, 7, 13, 15, 19, 21, 24, 26, 29), which binds three Zn, and the $\alpha$ domain (Cys33, 34, 36, 37, 41, 44, 48, 50, 57, 59, 60), which binds four.
The number of coordinated Zn (Fig.~\ref{fig:fes_overview}c) counts the ions with at least one cysteine contact. Each bound Zn was assigned to the domain of its nearest contacting cysteine, giving the number of Zn held by each domain and in total (ideal values 3, 4 and 7).
The number of cysteines per Zn (Fig.~\ref{fig:mt2_zncoord}) counts the cysteines in contact with each Zn, averaged over the number Zn ions of a domain following the method proposed in Ref.~\cite{white2014efficient}. It resolves the loss or exchange of individual ligands. Here each Zn was assigned to a domain once, from its nearest cysteine in the starting AlphaFold3 structure, and the same quantity evaluated on that structure is shown as reference.
Both quantities are integers per Zn and frame. In the time series they were smoothed per replica with a running average over 500 analysed frames ($10^5$ timesteps) and are shown as mean $\pm$ one standard deviation over the 10 replicas.

\subsection{Spectral and gradient-flow analysis}\label{subsec:svd}
To identify the most suitable target for low-rank adaptation, we performed a singular value decomposition of the weight matrices of every dense layer of the pre-trained model, from the post-RBF filter-generating layers of each interaction block down to the output layers (Fig.~\ref{fig:svd_spectra}). The resulting spectra are non-uniform across layer types. Whereas the downstream layers show slowly decaying spectra, indicating that a large fraction of the available directions carries appreciable signal, the first dense layer following the RBF expansion (\texttt{filter.0}) exhibits a strikingly peaked distribution in every interaction block: its singular values collapse after only a handful of dominant modes. The effective rank of this operator is therefore far smaller than its nominal dimension, so that the linear map it implements is confined to a low-dimensional subspace while the majority of directions in weight space remain essentially unused.

Two consequences follow, and it is worth separating them. The first concerns capacity: a rank-$r$ correction with $r$ comparable to the number of dominant singular values suffices to encode new couplings, which is the regime in which low-rank adaptation is expected to be effective~\cite{zeng2024the}. Quantitatively, two singular directions carry 90\% of the squared Frobenius norm of the first-block \texttt{filter.0}, against at least 40 for every other dense layer of the network apart from the final scalar energy readout, and at least 53 inside the interaction blocks (Tab.~\ref{tab:effective-rank}). This bounds the useful rank to a small range of values. The rank used, $r=1$, was selected through the rank sweep of Sec.~\ref{subsec:sweeps}. The second concerns preservation, and here the spectral analysis alone is not sufficient: spare capacity does not by itself guarantee that the pre-trained representation is untouched, because an unconstrained optimizer could rotate the update into the occupied directions. In the present construction that risk is removed at a different level, by the pair conditioning of Eq.~\eqref{eq:pair_lora_weight}. This, indeed, makes the update inert on pre-trained pairs regardless of the directions it occupies (Sec.~\ref{subsec:alora}). Weight decay on the adapter weights is retained as an additional regularizer that keeps each correction small and well conditioned.

A second, structural criterion concerns the computational graph of a model trained by force matching (Fig.~\ref{fig:abstract}). The input coordinates are first expanded into radial basis functions and then propagated through the forward pass to evaluate the energy. To obtain the forces, the energy is differentiated with respect to the input coordinates: this first backpropagation flows from the energy back to the positions, so the post-RBF dense layer, being closest to the input, is the last to be traversed and the first to enter the expression for the predicted force. The loss is then evaluated on those forces, and a second backpropagation updates the weights. An adaptation inserted at the very beginning of the network therefore acts on a layer with large leverage on the force-matching loss, so that even a very low-rank correction can produce a substantial change in the model's behaviour. The situation is reversed in energy-matching tasks, where the final layer is conventionally the natural target. The argument is not specific to MLCG: it applies to any objective in which the force component dominates, including the joint force and energy losses common in atomistic MLIPs, where forces are typically weighted heavily, especially early in training~\cite{batatia2022mace}. We stress that this is a structural motivation rather than a proof of optimality. The comparison against readout-layer adaptation (Sec.~\ref{sec:res_insertion}) is the empirical test.

The spectral criterion identifies a \emph{class} of layers, the \texttt{filter.0} of all four interaction blocks, rather than a single one. Among them we adapt the first, which follows from the locality assumption underlying standard GNNs and from the spatial extent of the fine-tuning data (Sec.~\ref{subsec:md}): confining the correction to the first block bounds the range over which the new chemistry can act to a single message-passing cutoff. We verify \textit{a posteriori} that this is sufficient for the targets of this study.

\subsection{Hyperparameter sweeps, layer ablation and baselines}\label{subsec:sweeps}
Every model in this section was trained exactly as in Sec.~\ref{subsec:trainsim}, on the same data and split, for 200 epochs, and the checkpoint after 100 epochs was simulated and analyzed in the same way as the model of the main text. The sweeps vary one setting at a time around the reference setting ($\alpha=0.1$, \texttt{filter.0} of the first interaction block, full training set) at each rank:
\begin{itemize}
    \item \textit{Rank:} $r\in\{1,2,4,8\}$. Since $\alpha$ is fixed at 0.1, the scaling $\alpha/r$ changes with the rank as well (0.1, 0.05, 0.025, 0.0125).
    \item \textit{Scaling:} $\alpha\in\{0.001,0.01,0.1,1\}$ at $r=1$.
    \item \textit{Training-set size:} 10, 25, 50 and 75\% of the training frames of every site, drawn at random within each site so that all 125 sites are kept, with the validation set unchanged, at $r=1$.
    \item \textit{Layer ablation:} pair-conditioned adapters on the second filter layer (\texttt{filter.2}), on the atom-wise layer before the convolution (\texttt{lin1}), on \texttt{filter.0} and \texttt{filter.2} together, and on all three, always in the first interaction block, at $r=1$.
    \item \textit{Baselines:} standard, pair-agnostic LoRA with the same appended Zn embedding, either on \texttt{filter.0} of the first interaction block, where one shared adapter acts on every edge, or on the second-to-last layer of the readout MLP (128$\to$64, immediately before the energy node), where it acts on every bead. Both these baselines used $r=1$ and $\alpha=0.1$ with 320 trainable parameters.
\end{itemize}
Retention was scored for every model on three chosen systems: 2EPC, 1AI0 and MT2, following the previous approach (Tab.~\ref{tab:sweep-retention}, Figs.~\ref{fig:grid_ranks}--\ref{fig:grid_ablation}). The runs that became numerically unstable are marked. Retention is highest at $r=1$ (40/40 replicas of 2EPC, 10/10 of 1AI0 and $7.0\pm0.0$ MT2 ions per replica) and lower at $r=4$ (18/40, 0/10, $5.8\pm1.3$) and $r=8$ (31/40, 8/10, $5.8\pm1.4$). At $r=1$, $\alpha=0.1$ is the model chosen, whereas $\alpha=0.01$ loses 1AI0 (0/10) and $\alpha=1$ retains less everywhere (31/40, 3/10, $5.2\pm0.9$). Retention increases with the training-set size and saturates at 75\% (2EPC: 26, 29, 35 and 40 of 40 replicas from 10 to 75\%). Adapting further layers of the first block in addition to, or instead of, \texttt{filter.0} does not improve retention, and several of these models become unstable in simulation. The model of the main text was therefore selected on the basis of retention rather than validation loss.

\backmatter
\clearpage
\section*{Supplementary information}
The Supplementary Information is appended after the references: Section S1, Supplementary Figs. S1--S15, Tables S1--S10.

\section*{Acknowledgements}

We thank the members of the Clementi and No\'e groups for support and useful discussions.
We are thankful for the computing time provided on the super-computer Lise at NHR@ZIB as part of the NHR infrastructure (projects beb00036, beb00038, beb00040 and bep00118). The authors thank the Gauss Centre for Supercomputing e.V. (GCS) for providing computing time on the Supercomputer JUWELS~\cite{JUWELS} (project mlcgext) and JUPITER (project e-reg-2025r02-354) at the J\"ulich Supercomputing Centre. JUWELS is supported by GCS through funding by the German Federal Ministry of Research, Technology and Space and the Ministry of Culture and Science of the State of North Rhine-Westphalia. JUPITER is supported by the EuroHPC JU and GCS through funding by the European Commission, the German Federal Ministry of Research, Technology and Space, and the Ministry of Culture and Science of the State of North Rhine-Westphalia. We are thankful to the HPC Service of FUB-IT, Freie Universit\"at Berlin, and the HPC Service of the Physics department, Freie Universit\"at Berlin.

\section*{Declarations}

\section*{Funding}
This work was supported by the Deutsche Forschungsgemeinschaft (DFG) through SFB/TRR 186 (project A12) and SFB 1114 (projects B03, B08 and A04); by the Einstein Foundation Berlin (project 0420815101); by the Bundesministerium f\"ur Bildung und Forschung (BMBF) through project FAIME (01IS24076), and by a Marie Sklodowska-Curie fellowship to L.G., with Grant agreement ID 101209411.

\section*{Ethics approval and consent to participate}
Not applicable.
\section*{Consent for publication}
The authors give their consent for publication.
\section*{Materials availability}
Not applicable.
\section*{Competing interests}
The authors declare no competing interests.
\section*{Data availability}
The coarse-grained fine-tuning dataset, the input files required to regenerate it from the deposited PDB entries listed in Tab.~\ref{tab:zn-pdb-entries}, the trained ALoRA adapter weights, and the simulation trajectories underlying every figure are deposited in a private repository and will be available to the public after acceptance.

\section*{Code availability}
The ALoRA implementation is released as part of the \texttt{mlcg-ft} package.
\texttt{mlcg-ft} will be available after acceptance.
This library has been designed to be part of the open-source \texttt{mlcg} framework~\cite{mlcg020}.

\clearpage
\bibliography{sn-bibliography_v2}

\clearpage
\setcounter{section}{0}\setcounter{subsection}{0}%
\setcounter{figure}{0}\setcounter{table}{0}\setcounter{equation}{0}%
\renewcommand{\thetable}{S\arabic{table}}%
\renewcommand{\thefigure}{S\arabic{figure}}%
\renewcommand{\theequation}{S\arabic{equation}}%
\renewcommand{\thesection}{S\arabic{section}}%
\renewcommand{\theHtable}{S\arabic{table}}%
\renewcommand{\theHfigure}{S\arabic{figure}}%
\renewcommand{\theHequation}{S\arabic{equation}}%
\renewcommand{\theHsection}{S\arabic{section}}%
\makeatletter
\providecommand{\ContinuedFloat}{\addtocounter{figure}{-1}\renewcommand{\theHfigure}{S\arabic{figure}cont}\let\addcontentsline\@gobblethree}%
\def\ext@figure{slof}\def\ext@table{slot}%
\let\SI@addcontentsline\addcontentsline
\renewcommand*{\addcontentsline}[3]{\SI@addcontentsline{#1}{#2}{#3}%
  \def\@tempa{#1}\def\@tempb{toc}%
  \ifx\@tempa\@tempb\addtocontents{stoc}{\protect\contentsline{#2}{#3}{\thepage}{\@currentHref}\protected@file@percent}\fi}%
\makeatother
\begin{center}
{\Large\bfseries Supplementary Information}\\[1ex]
{\large Injecting new chemistry into a machine-learned coarse-grained protein foundation model}
\end{center}
\vspace{2ex}

\makeatletter
\section*{Contents}\@starttoc{stoc}
\section*{List of Figures}\@starttoc{slof}
\section*{List of Tables}\@starttoc{slot}
\makeatother
\clearpage

\section{Positioning of the adaptation in the network structure}\label{sec:res_insertion}
We test our choice for adapter position against the widespread one in MLIP adaptation: applying LoRA, or its derivatives, to the readout layer.
This is typically justified by the assumption that the representations learned by foundational models are broadly correct, and adaptation should act on the layer closest to the output, correcting the predicted property for a specific downstream task. To probe this assumption we applied standard LoRA to the second-to-last hidden layer of the readout MLP of the pre-trained MLCG model~\cite{charron2025navigating}, immediately before the readout scalar energy node, and repeated the entire evaluation.

Two observations emerge. First and most directly, the new zinc--amino-acid interactions are not learned effectively enough to keep the ion bound: this adaptation retains the holo state in 3 of 164 replicas against 155 of 164 for ALoRA and keeps $2.3\pm1.6$ of the seven MT2 ions (Tab.~\ref{tab:holo-retention}). Second, the readout-level adaptation also describes the protein \emph{worse} than the unmodified MLCG model: in its  surviving 1K81 replica the Zn-vicinity RMSD rises to $0.62$~nm and $Q$ falls to $0.35$, it loses most of the $\beta$-sheet of 1K81 (Fig.~\ref{fig:multi_dssp_variants}), and its 5BQ1 ensemble drifts further from the crystal structure than the pre-trained one (Fig.~\ref{fig:fes_all}). Acting on the output layer can therefore  degrade the protein MLCG model rather than merely not improving it. This is a byproduct of the fact that the readout is atom-wise and shared: it cannot be conditioned on a pair-specific Zn--Cys interaction.

The standard pair-agnostic correct LoRA on the same first dense layer, with the same rank and data, does not retain the ion in any of the 164 replicas and coordinates $0.7\pm1.0$ of the seven MT2 ions (Tab.~\ref{tab:holo-retention}), and at the same time changes the metal-free proteins (Fig.~\ref{fig:forgetting}c, Fig.~\ref{fig:fes_all}). Inserting the update at the first filter layer is therefore not sufficient on its own: pair conditioning is what allows a rank-one update to express a Zn-specific coupling.\\
A layer ablation gives the complementary result (Sec.~\ref{subsec:sweeps}, Fig.~\ref{fig:grid_ablation}): pair-conditioned adapters placed on other layers of the first block, or on several layers at once, retain the metal less reliably than on \texttt{filter.0} alone, and some of these simulations become unstable.

To rule out that the advantage of ALoRA is coming only from an increased expressivity merely traceable to a larger number of parameters, we compared it with the standard, pair-agnostic LoRA on \texttt{filter.0} with rank $r=26$, which has the same 5{,}120 trainable parameters (Tab.~\ref{tab:retention-R26}). Counting the fraction of replicas in which the ions stays bound to the protein shows that increasing the parameter counts do improve the baseline but ALoRA remains significantly better. The gain therefore comes from the pair conditioning rather than from the number of parameters.
These findings are consistent with the argument developed in Sec.~\ref{sec:res_strategy}, that in a force-matching setting the appropriate layer to adapt is the first dense layer following the RBF expansion rather than the one closest to the scalar output.

\clearpage

\section{SVD spectra}

\begin{figure}[h]
    \centering
    \includegraphics[width=\linewidth]{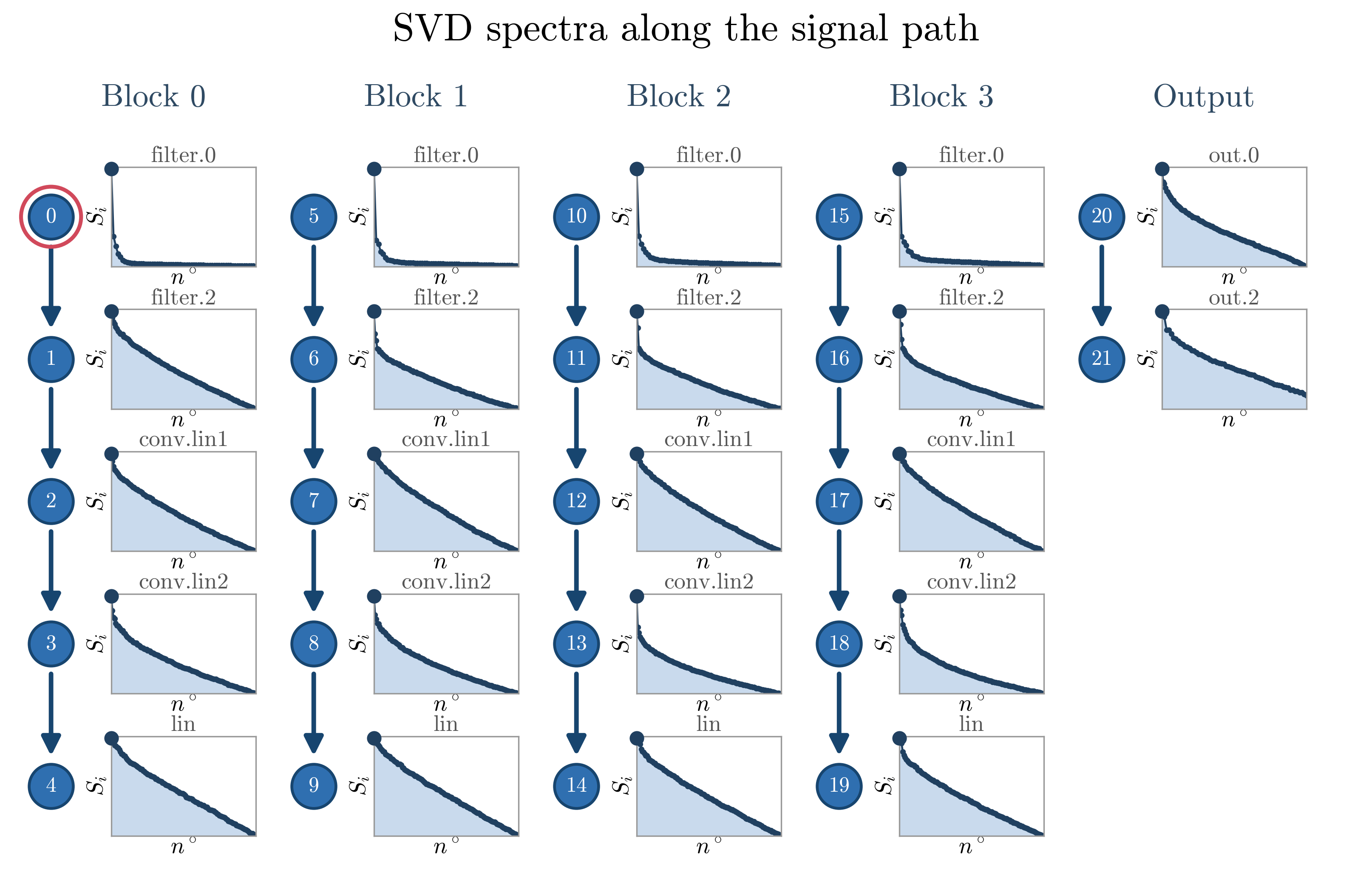}
    \caption[\textbf{Singular-value spectra of every dense layer of the SchNet
    force field.}]{\textbf{Singular-value spectra of every dense layer of the SchNet
    force field.} Layers are arranged block by block along the signal path (input on the
    left, output on the right) and ordered top-to-bottom within each block
    (\texttt{filter.0} $\rightarrow$ \texttt{filter.2} $\rightarrow$
    \texttt{conv.lin1} $\rightarrow$ \texttt{conv.lin2} $\rightarrow$
    \texttt{lin}). Each inset reports the singular values $S_i$ normalized by
    the largest one, $S_i/S_{\max}$, as a function of the singular-value index
    $n$. The leading singular value is highlighted as an enlarged
    marker. In all four interaction blocks the first filter layer
    (\texttt{filter.0}) exhibits a markedly steeper spectral decay than every
    other layer: its singular values collapse to near zero after only a
    handful of components, indicating a clearly lower effective rank. The
    remaining layers retain substantial weight over a much broader range of
    singular values, i.e.\ a higher effective rank. The spectral criterion
    therefore selects the \texttt{filter.0} layers as a class. The red ring
    marks the one that is actually adapted, in the first interaction block,
    which is selected among them by the locality argument of the main text
    (Sec.~2.1). Table~\ref{tab:effective-rank} gives the same information with numbers.}
    \label{fig:svd_spectra}
\end{figure}

\begin{table}[htbp]
    \centering
    \caption[\textbf{Effective rank of every dense layer of the pre-trained MLCG model.}]{\textbf{Effective rank of every dense layer of the pre-trained MLCG model.}
    $k_{90}$ is the number of singular directions carrying 90\% of the squared Frobenius
    norm of the weight matrix. IB$t$ denotes interaction block $t$ (IB0 is the first).
    \texttt{filter.0} and \texttt{filter.2} are the two layers of the filter network,
    \texttt{lin1} and \texttt{lin2} the atom-wise layers before and after the convolution,
    and \texttt{lin} the atom-wise layer after the activation. Shapes are input $\times$
    output. In every block \texttt{filter.0} is an order of magnitude lower in effective
    rank than any other layer.}
    \label{tab:effective-rank}
    \begin{tabular}{llcccc}
        \toprule
        & & \multicolumn{4}{c}{$k_{90}$} \\
        \cmidrule(lr){3-6}
        \textbf{Layer} & \textbf{Shape} & \textbf{IB0} & \textbf{IB1} & \textbf{IB2} & \textbf{IB3} \\
        \midrule
        \texttt{filter.0} & $64\times128$   & \textbf{2} & \textbf{3} & \textbf{5} & \textbf{7} \\
        \texttt{filter.2} & $128\times128$  & 63 & 61 & 61 & 60 \\
        \texttt{lin1}     & $128\times128$  & 63 & 63 & 63 & 63 \\
        \texttt{lin2}     & $128\times128$  & 61 & 59 & 57 & 53 \\
        \texttt{lin}      & $128\times128$  & 67 & 66 & 65 & 64 \\
        \midrule
        \multicolumn{6}{l}{\textit{Readout MLP}} \\
        \texttt{out.0}    & $128\times128$  & \multicolumn{4}{c}{65} \\
        \texttt{out.2}    & $128\times64$   & \multicolumn{4}{c}{40} \\
        \texttt{out.4}    & $64\times1$     & \multicolumn{4}{c}{1} \\
        \bottomrule
    \end{tabular}
\end{table}

\clearpage
\section{Model, training and prior}

\begin{table}[htbp]
    \centering
    \caption[\textbf{Training and simulation settings of the ALoRA model.}]{\textbf{Training and simulation settings of the ALoRA model.}}
    \label{tab:training}
    \begin{tabular}{ll}
        \toprule
        \multicolumn{2}{l}{\textit{Architecture (frozen, from the foundation model)}} \\
        SchNet & $H=F=128$, $L=4$ interaction blocks, $\tanh$ activation \\
        Radial basis & 64 exponential-normal functions, cosine cutoff 15~\AA \\
        Bead types & 25 pre-trained + Zn injected \\
        Parameters & 324{,}480 \\
        \midrule
        \multicolumn{2}{l}{\textit{Adaptation}} \\
        Adapted layer & \texttt{filter.0} of the first interaction block ($64\to128$) \\
        Pair adapters & 26 (25 Zn--$X$ and Zn--Zn) \\
        Rank, scaling & $r=1$, $\alpha=0.1$, update scaled by $\alpha/r=0.1$ \\
        Initialisation & $B=0$; $A$ Kaiming-uniform; Zn embedding $\mathcal{N}(0,0.02^2)$ \\
        Trainable parameters & $26\times192+128=5{,}120$ (1.6\%) \\
        \midrule
        \multicolumn{2}{l}{\textit{Data}} \\
        Sites, frames & 125 sites $\times$ 5{,}000 frames (20~ps apart) \\
        Split & random per site, 4{,}000 training / 1{,}000 validation frames \\
        Loss & $\Delta$ CG forces (Eq.~11 of the main text) \\
        \midrule
        \multicolumn{2}{l}{\textit{Optimisation}} \\
        Optimiser & AdamW, learning rate $10^{-3}$, $\beta=(0.9,0.999)$, decoupled weight decay 0.01 \\
        Scheduler & constant learning rate, no gradient clipping \\
        Batch & 64 frames per GPU, 8 NVIDIA GH200 (512 per step) \\
        Epochs & 200 trained (epoch 100 used in main) \\
        Cost & $\approx$4.4 min per epoch\\
        \midrule
        \multicolumn{2}{l}{\textit{Simulation}} \\
        Integrator & BAOAB Langevin, $\Delta t=4$~fs, $\gamma=1$~ps$^{-1}$, $T=300$~K\\
        Output & coordinates every 80~fs; analyses every 0.8~ps \\
        Length & $2\times10^6$ steps (zinc proteins), $4\times10^6$ (chignolin, Trp-cage, MT2) \\
        \bottomrule
    \end{tabular}
\end{table}

\begin{table}[htbp]
    \centering
    \caption[\textbf{Excluded-volume for the Zn repulsion prior}]{\textbf{Excluded-volume for the Zn repulsion prior}, $U(r)=(\sigma_{\mathrm{Zn}-X}/r)^6$ (main text Eq.~3), for every bead type $X$. Side-chain beads are the C$_\beta$ of the residue (C$\alpha$ for Gly).}

    \label{tab:prior-sigma}
    \begin{tabular}{lc@{\hspace{2.5em}}lc@{\hspace{2.5em}}lc}
        \toprule
        $X$ & $\sigma_{\mathrm{Zn}-X}$ (\AA) & $X$ & $\sigma_{\mathrm{Zn}-X}$ (\AA) & $X$ & $\sigma_{\mathrm{Zn}-X}$ (\AA) \\
        \midrule
        N & 2.85 & Ala & 3.35 & Leu & 3.75 \\
        C$\alpha$ & 2.95 & \textbf{Cys} & \textbf{2.45} & Met & 3.65 \\
        C & 2.65 & Asp & 3.45 & Asn & 3.35 \\
        O & 1.75 & Glu & 3.55 & Pro & 3.55 \\
        \textbf{Zn} & \textbf{3.25} & Phe & 3.55 & Gln & 3.65 \\
           &      & Gly (C$\alpha$) & 3.45 & Arg & 3.65 \\
           &      & \textbf{His} & \textbf{3.05} & Ser & 3.45 \\
           &      & Ile & 3.65 & Thr & 3.65 \\
           &      & Lys & 3.65 & Val & 3.75 \\
           &      & Trp & 3.55 & Tyr & 3.55 \\
        \bottomrule
    \end{tabular}
\end{table}

\clearpage
\section{Preservation of the pre-trained model}

\begin{table}[htbp]
    \centering
    \caption[\textbf{Network forces on metal-free proteins.}]{\textbf{Network forces on metal-free proteins.} Largest and root-mean-square difference between the forces of the network term of each fine-tuned model and of the pre-trained model, over all beads of 8 configurations of chignolin (CLN, 49 beads) and Trp-cage (TRP, 97 beads), in kcal\,mol$^{-1}$\,\AA$^{-1}$. The prior terms are identical for these proteins: the fine-tuned priors differ from the pre-trained ones only by the added Zn row of the repulsion table. For reference, the RMS force of the pre-trained network is 13.3 (CLN) and 13.2 (TRP).}
    \label{tab:force-equivalence}
    \begin{tabular}{lcccc}
        \toprule
        & \multicolumn{2}{c}{\textbf{CLN}} & \multicolumn{2}{c}{\textbf{TRP}} \\
        \cmidrule(lr){2-3} \cmidrule(lr){4-5}
        \textbf{Model} & max $|\Delta F|$ & RMS $\Delta F$ & max $|\Delta F|$ & RMS $\Delta F$ \\
        \midrule
        ALoRA, $r=1$ & $2.8\times10^{-5}$ & $6.4\times10^{-6}$ & $2.9\times10^{-5}$ & $6.7\times10^{-6}$ \\
        ALoRA, $r=2$ & $2.3\times10^{-5}$ & $6.3\times10^{-6}$ & $3.0\times10^{-5}$ & $6.8\times10^{-6}$ \\
        LoRA (filter.0), $r=1$ & 29.1 & 3.8 & 23.8 & 2.6 \\
        LoRA (out-layer), $r=1$ & 39.7 & 4.9 & 22.6 & 2.6 \\
        \bottomrule
    \end{tabular}
\end{table}

\begin{figure}[htbp]
  \centering
  \includegraphics[width=\textwidth]{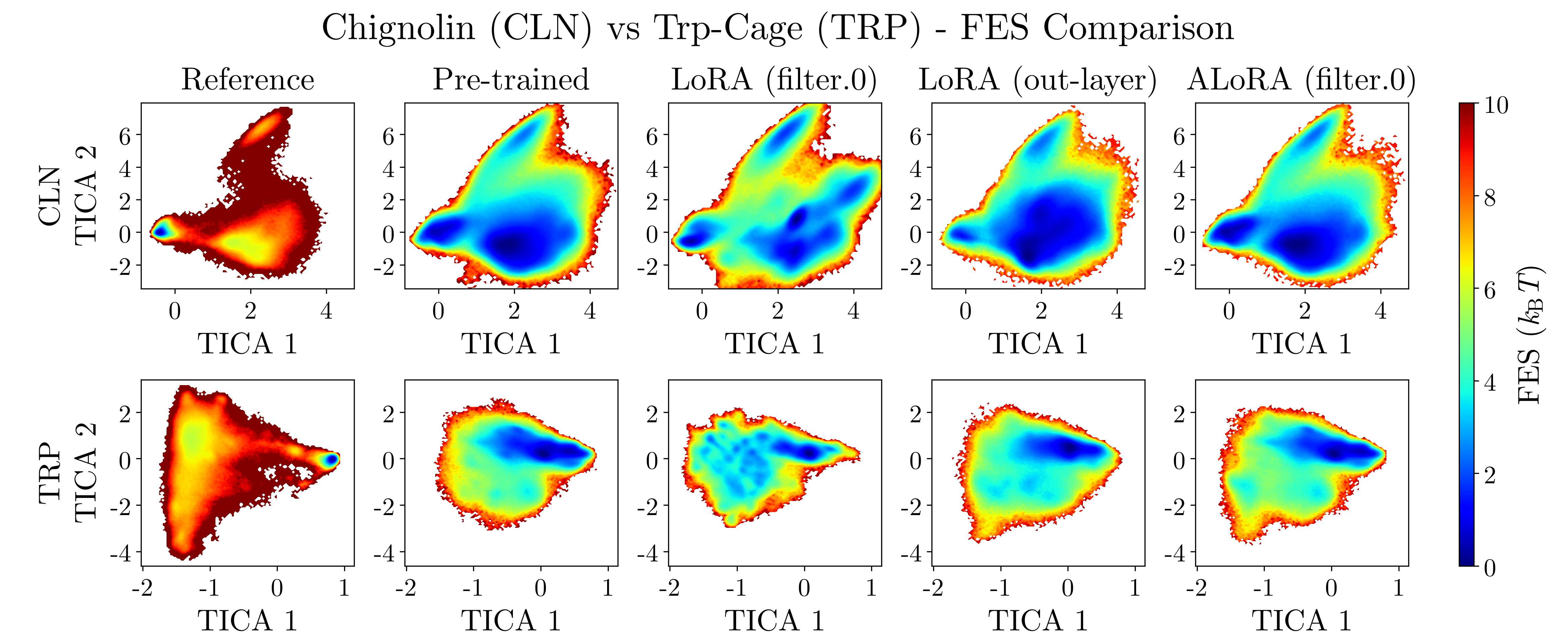}
  \caption[\textbf{Forgetting is avoided with ALoRA on two benchmark systems}]{\textbf{Forgetting is avoided with ALoRA on two benchmark systems} Two-dimensional FES in the space of the two slowest TICA components (TICA~1, TICA~2) for \emph{Top:} Chignolin (CLN) and \emph{Bottom:} Trp-cage (TRP). Columns compare five force fields: the all-atom reference (\emph{Reference}), the pre-trained CG force field (\emph{Pre-trained}), standard pair-agnostic LoRA on the same first dense layer (\emph{LoRA (filter.0)}) and  on the readout layer (\emph{LoRA (out-layer)}) and ALoRA on the first dense layer (\emph{ALoRA (filter.0)}). All the adapted models have rank $r=1$ and were trained on the same zinc data. Each CG surface consist of 90 (CLN) or 70 (TRP) independent simulations. Free energy is expressed in $k_\mathrm{B}T$ and values above $10\,k_\mathrm{B}T$ are clipped. On these metal-free proteins ALoRA returns the pre-trained forces to $1e^{-5}$ kcal\,mol$^{-1}$\,\AA$^{-1}$)$^2$ (Table~\ref{tab:force-equivalence}), so its surfaces differ from the pre-trained ones only by sampling, whether both standard LoRA variants change them.}
  \label{fig:full-forgetting}
\end{figure}

\begin{figure}[htbp]
  \centering
  \includegraphics[width=\textwidth]{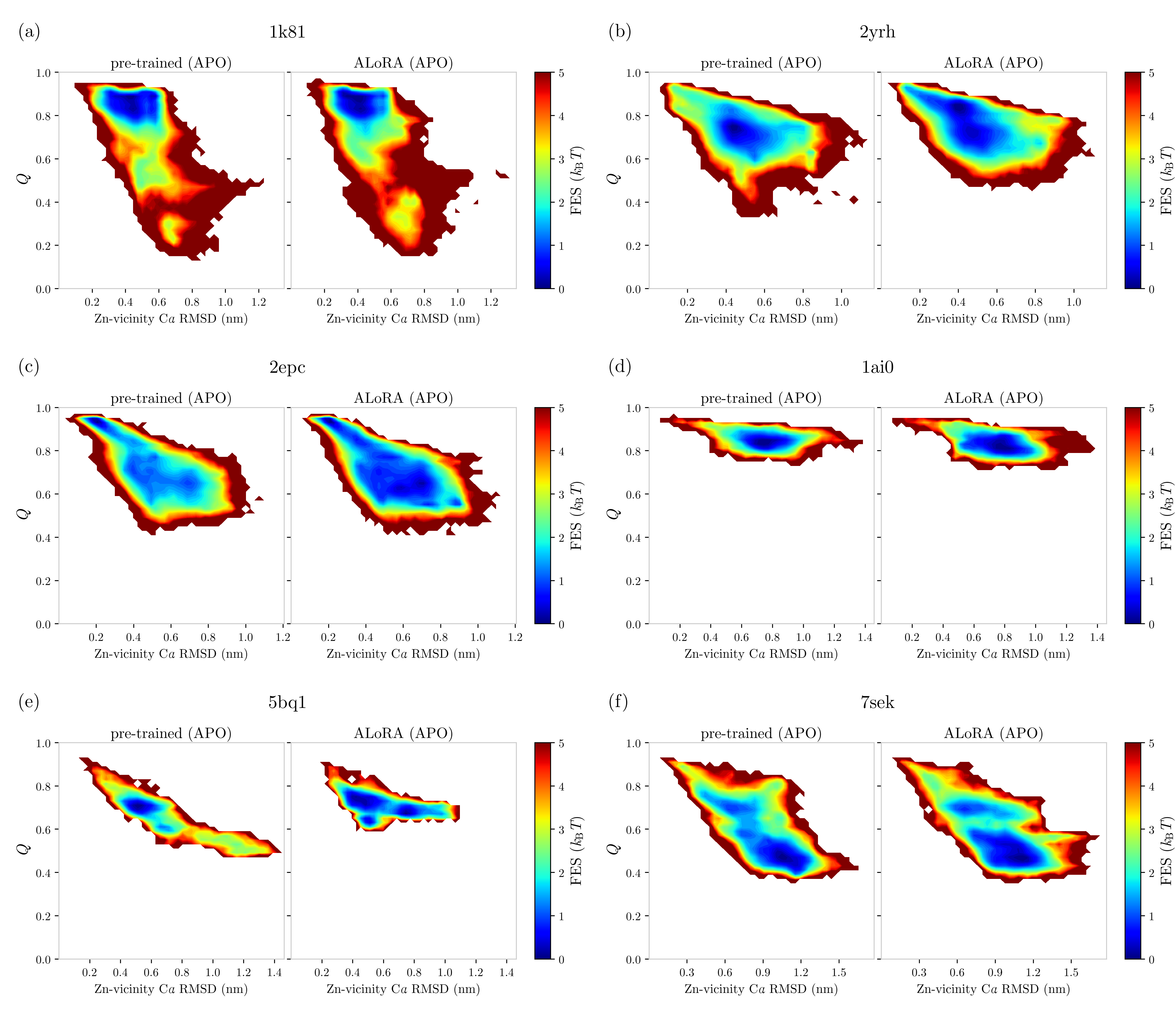}
  \caption[\textbf{Apo simulations of the zinc proteins with the pre-trained model and with ALoRA.}]{\textbf{Apo simulations of the zinc proteins with the pre-trained model and with ALoRA.} Free-energy surfaces in (Zn-vicinity C$\alpha$ RMSD, $Q$) of the six zinc proteins simulated without their metal, with the pre-trained model (left of each pair) and with ALoRA (right), from the same starting configurations and with the same number of replicas. Without Zn the two force fields are identical (Table~\ref{tab:force-equivalence}), so every difference between the two surfaces of a pair is sampling limitation. Free energy in $k_\mathrm{B}T$, clipped at $5\,k_\mathrm{B}T$.}
  \label{fig:apo_control}
\end{figure}

\clearpage
\section{Further Results}

\begin{figure}[p]
  \centering
  \includegraphics[width=\textwidth,height=0.88\textheight,keepaspectratio]{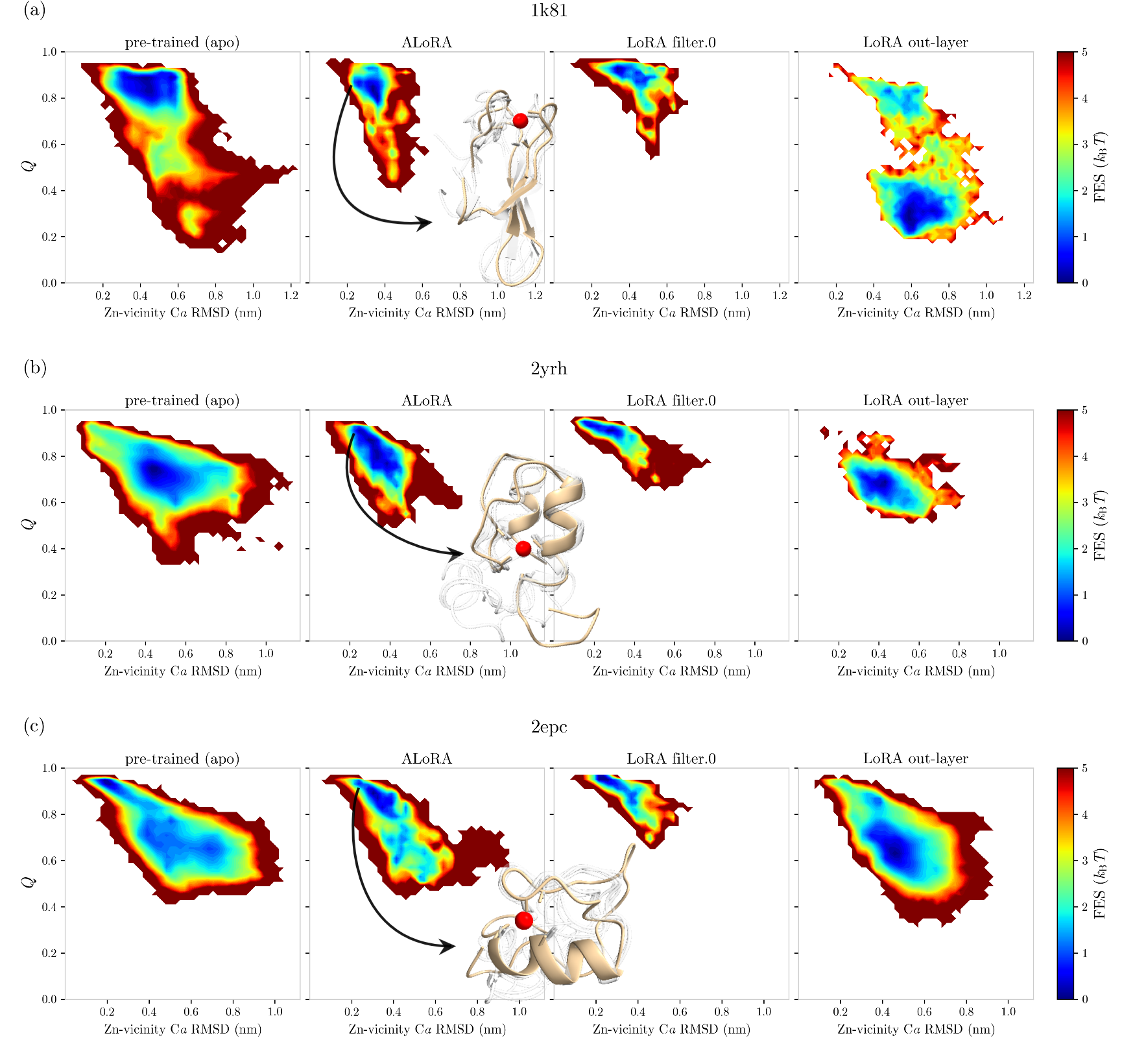}
  \caption[\textbf{Free-energy surfaces for all zinc proteins.}]{\textbf{Free-energy surfaces for all zinc proteins.}
    Each row shows the two-dimensional FES in (Zn-vicinity C$\alpha$ RMSD,
    native-contact fraction $Q$) space for one system: \textbf{(a)},~1K81 (\textit{Cys}$_4$ zinc finger); \textbf{(b)},~2YRH (\textit{Cys}$_2$\textit{His}$_2$ zinc finger); \textbf{(c)},~2EPC (\textit{Cys}$_3$\textit{His}$_1$ zinc finger).
    }
  \label{fig:fes_all}
\end{figure}

 \begin{figure}[p]
    \ContinuedFloat
    \centering
    \includegraphics[width=\textwidth,height=0.88\textheight,keepaspectratio]{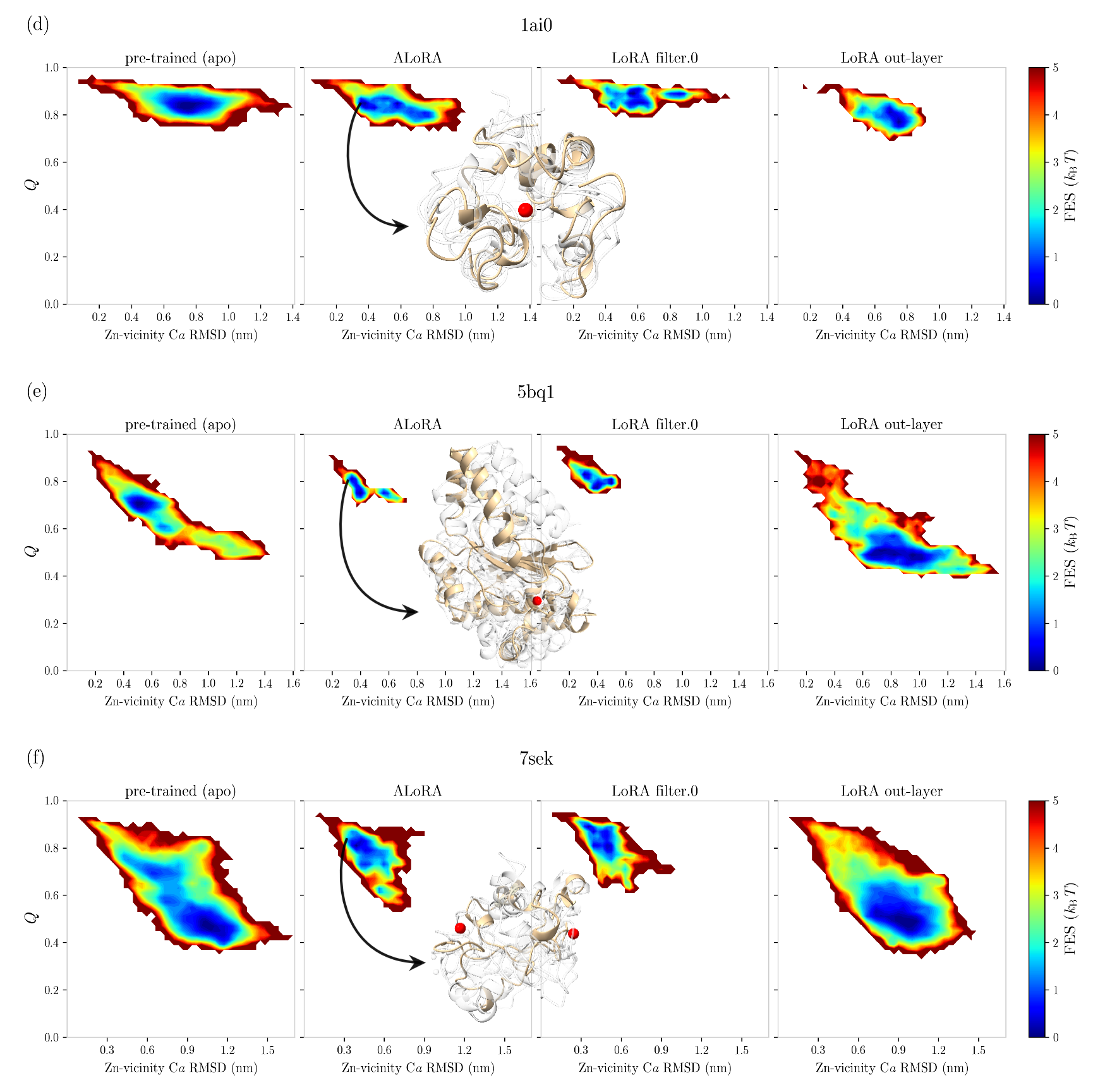}
    \caption[]{(Continued) \textbf{(d)},~1AI0 (R6 insulin, \textit{His}$_3$ site); \textbf{(e)},~5BQ1 ($\beta$-carbonic anhydrase); \textbf{(f)},~7SEK (zinc finger with one \textit{Cys}$_4$ and one \textit{Cys}$_2$\textit{His}$_2$ site).
    Columns: apo simulation with the pre-trained model (no zinc), ALoRA, standard LoRA on the same layer, LoRA (filter.0) and standard LoRA on the readout layer, LoRA (out-layer). Each fine-tuned panel keeps the replicas classified as holo. Where a model did not retained any Zn in any replica of a system, the panel shows the surface computed from its apo replicas (see Tab.~\ref{tab:holo-retention} for reference). The readout-layer holo panels of 1K81, 2YRH and 1AI0 come from a single replica each.
    Free energy is expressed in $k_\mathrm{B}T$ with values above $5\,k_\mathrm{B}T$ clipped.}
  \end{figure}

\begin{table}[htbp]
    \centering
    \caption[\textbf{Zinc retention on the test systems.}]{\textbf{Zinc retention on the test systems.} Replicas in which the ion stays bound to the protein (any Cys or His C$_\beta$ within 5~\AA{}) , for ALoRA and for standard LoRA on the same first dense layer (filter.0) and on the readout layer (out-layer), all with rank $r=1$ and trained on the same data. For MT2 the Zn ions coordinated by cysteines over the last quarter of the runs (out of 7), mean $\pm$ s.d.\ over 10 replicas. }
    \label{tab:holo-retention}
    \begin{tabular}{lcccc}
        \toprule
        \textbf{System} & \textbf{Replicas} & \textbf{ALoRA} & \textbf{LoRA (filter.0)} & \textbf{LoRA (out-layer)} \\
        \midrule
        1K81 & 40 & 40  & 0  & 1  \\
        2YRH & 40 & 36  & 0  & 1  \\
        2EPC & 40 & 40  & 0  & 0 \\
        1AI0 & 10 & 10  & 0  & 1  \\
        5BQ1 & 4  & 2   & 0  & 0  \\
        7SEK & 30 & 27  & 0  & 0  \\
        \midrule
        \textbf{Total} & \textbf{164} & \textbf{155 (94\%)} & \textbf{0} & \textbf{3 (2\%)} \\
        \midrule
        MT2 (Zn of 7) & 10 & $7.0 \pm 0.0$ & $0.7 \pm 1.0$ & $2.3 \pm 1.6$ \\
        \bottomrule
    \end{tabular}
\end{table}

\begin{figure}[htbp]
  \centering
  \includegraphics[width=\textwidth]{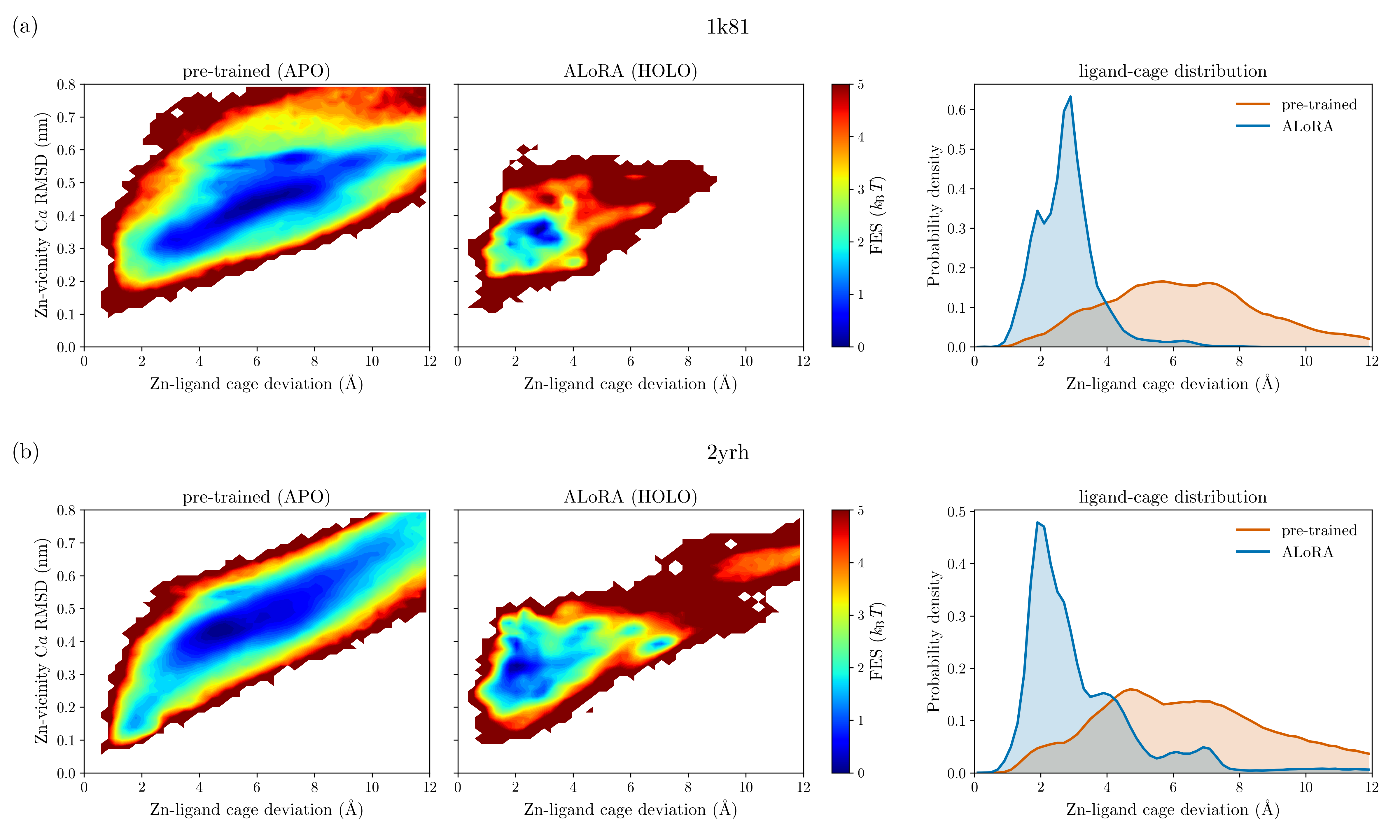}
  \caption[\textbf{Local structure analysis in 1K81 and 2YRH.}]{\textbf{Local structure analysis in 1K81 and 2YRH.} Left: free energy ($k_\mathrm{B}T$) as a function of the cage deviation, the RMS deviation of the six C$_\beta$--C$_\beta$ distances among the four ligands from their crystal values, and of the Zn-vicinity C$\alpha$ RMSD, for the pre-trained model (apo) and ALoRA (holo). Right: distribution of the cage deviation. \textbf{(a)},~1K81 (Cys110, Cys113, Cys131, Cys134). \textbf{(b)},~2YRH (Cys13, Cys16, His29, His33). With ALoRA the cage closes in both proteins (ALoRA models shift the distribution peak from 6.3 to 2.8~\AA{} for 1K81 and from 6.4 to 2.7~\AA for 2YRH).}
  \label{fig:zn_cage}
\end{figure}

\begin{figure}[tbp]
  \centering
  \includegraphics[width=\textwidth,height=0.82\textheight,keepaspectratio]{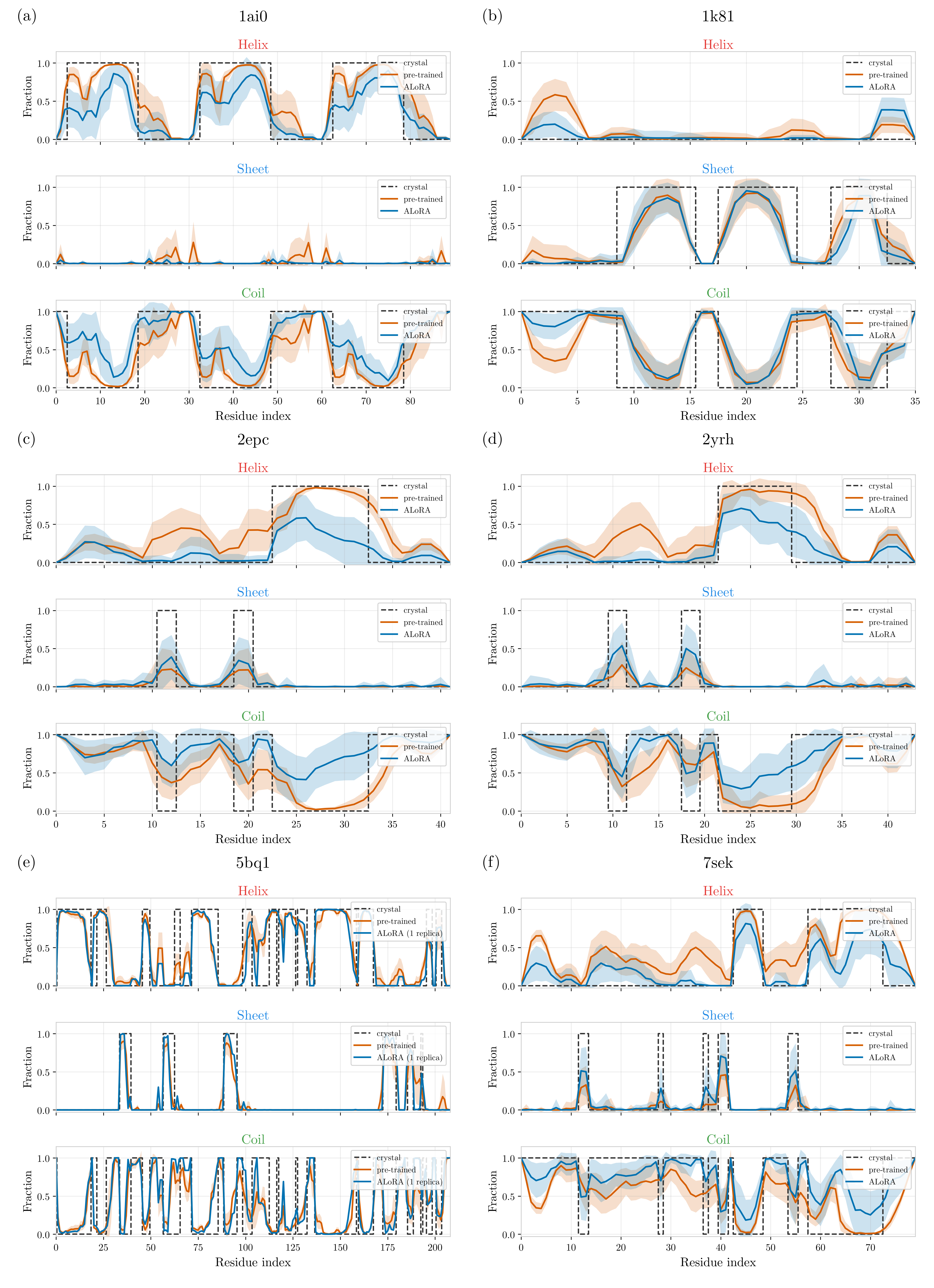}
  \caption[\textbf{Per-residue secondary-structure propensity for all tested}]{
        \textbf{Per-residue secondary-structure propensity for all tested
        zinc-binding proteins.}
        Each block shows the Dictionary of Protein Secondary Structure (DSSP) secondary-structure content (H, $\alpha$-helix; E, $\beta$-sheet; C, coil) as a function of residue index for one protein, split into three stacked panels (top to bottom: Helix, Sheet, Coil): \textbf{(a)},~1AI0 (R6 human insulin hexamer, \textit{His}$_3$ site), \textbf{(b)},~1K81 (\textit{Cys}$_4$ zinc finger), \textbf{(c)},~2EPC (\textit{Cys}$_3$\textit{His}$_1$ zinc finger), \textbf{(d)},~2YRH (\textit{Cys}$_2$\textit{His}$_2$ zinc finger), \textbf{(e)},~5BQ1 ($\beta$-carbonic anhydrase), \textbf{(f)},~7SEK (multinuclear zinc finger, \textit{Cys}$_4$ and \textit{Cys}$_2$\textit{His}$_2$ sites).
        In every panel the $y$-axis is the fraction of frames in which a residue adopts the given state. The black dashed step line is the crystal-structure assignment. Solid lines are ensemble means and shaded bands span $\pm1$ standard deviation across the replicas of each ensemble.
        Orange: pre-trained CG model (apo).
        Blue: ALoRA fine-tuned model (holo).
}
  \label{fig:multi_dssp}
\end{figure}

\begin{figure}[tbp]
  \centering
  \includegraphics[width=\textwidth,height=0.82\textheight,keepaspectratio]{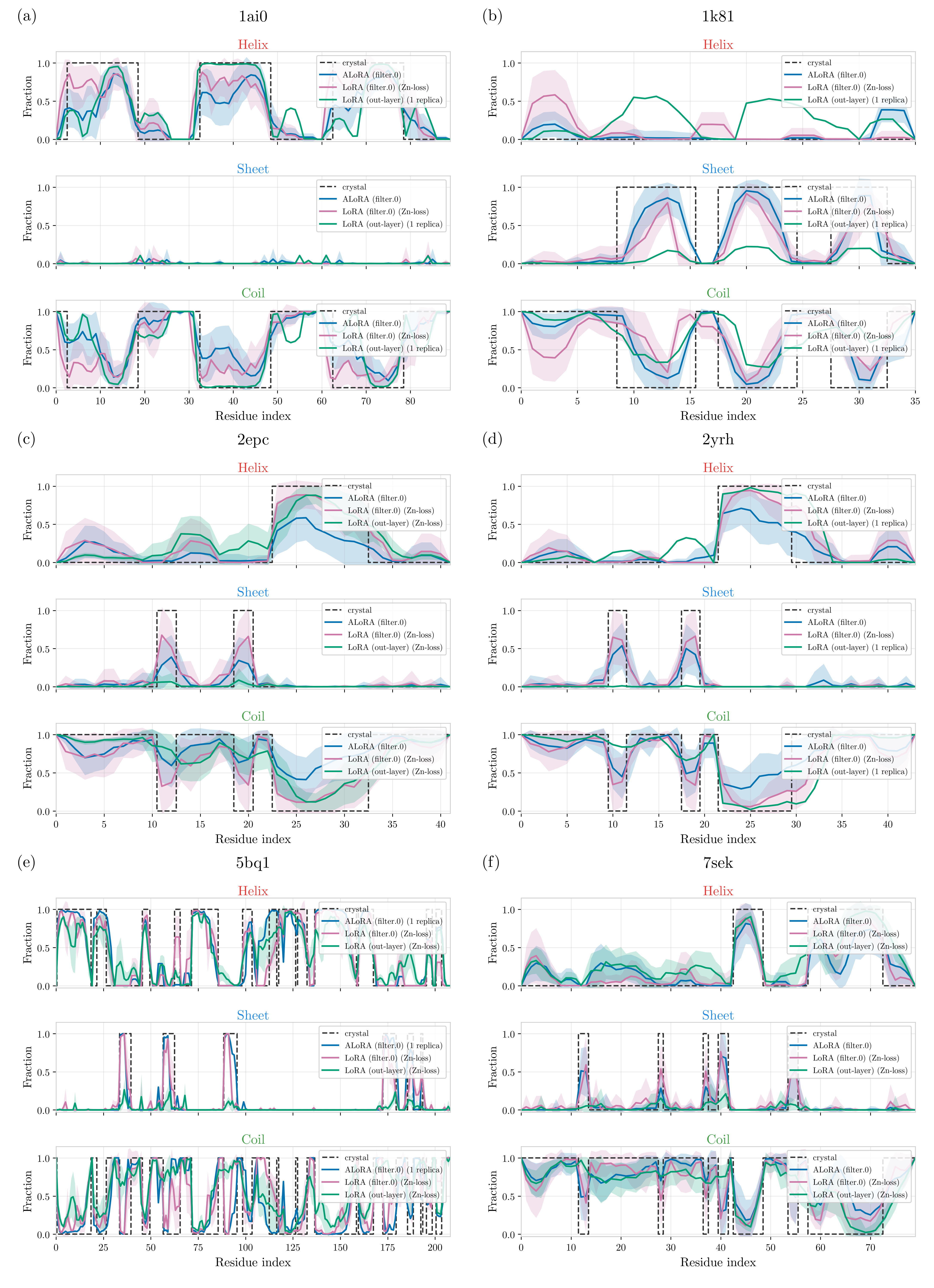}
  \caption[\textbf{Secondary structure with ALoRA and with the standard-LoRA baselines.}]{\textbf{Secondary structure with ALoRA and with the standard-LoRA baselines.} Same layout and systems as Fig.~\ref{fig:multi_dssp}, comparing ALoRA (blue) with LoRA (filter.0) (pink) and LoRA (out-layer) (green), all $r=1$, with the crystal assignment (black dashed). Ensembles are the holo replicas of each model. ``(Zn-loss)'' marks models where the metal ion was not retained, whose apo replicas are shown. The readout-layer LoRA loses most of the $\beta$-sheet of 1K81 (sheet fraction 0.11 over the crystal strands, against 0.57 for ALoRA).}
  \label{fig:multi_dssp_variants}
\end{figure}

\begin{figure}[htbp]
  \centering
  \includegraphics[width=\textwidth]{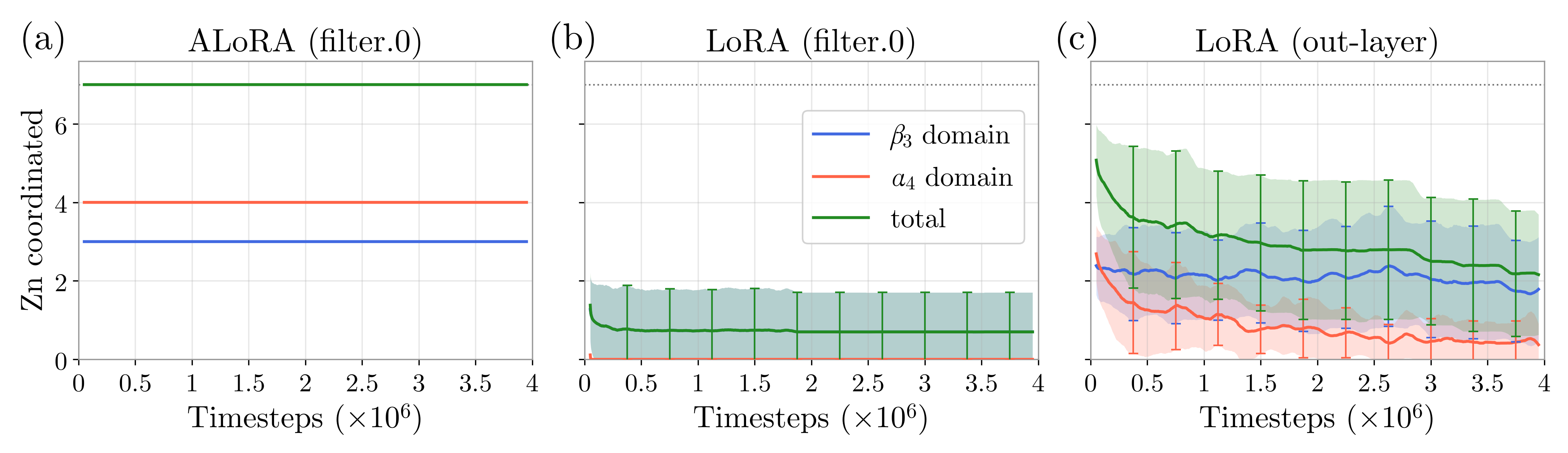}
  \caption[\textbf{Zinc retention in MT2 for ALoRA and the standard-LoRA baselines.}]{\textbf{Zinc retention in MT2 for ALoRA and the standard-LoRA baselines.} Number of Zn ions coordinated by the cysteines of the $\beta$ domain (Cys5--Cys29, blue), of the $\alpha$ domain (Cys33--Cys60, red) and in total (green), as in main-text Fig.~3c, for \textbf{(a)}~ALoRA, \textbf{(b)}~LoRA (filter.0) and \textbf{(c)}~LoRA (out-layer), all $r=1$. Mean (0.4~ns running window) $\pm$ standard deviation over 10 replicas. Error bars are plotted every 1.5~ns. Over the last quarter of the runs: $7.0\pm0.0$, $0.7\pm1.0$ and $2.3\pm1.6$ ions.}
  \label{fig:mt2_baselines}
\end{figure}

\begin{figure}[htbp]
  \centering
  \includegraphics[width=0.9\textwidth]{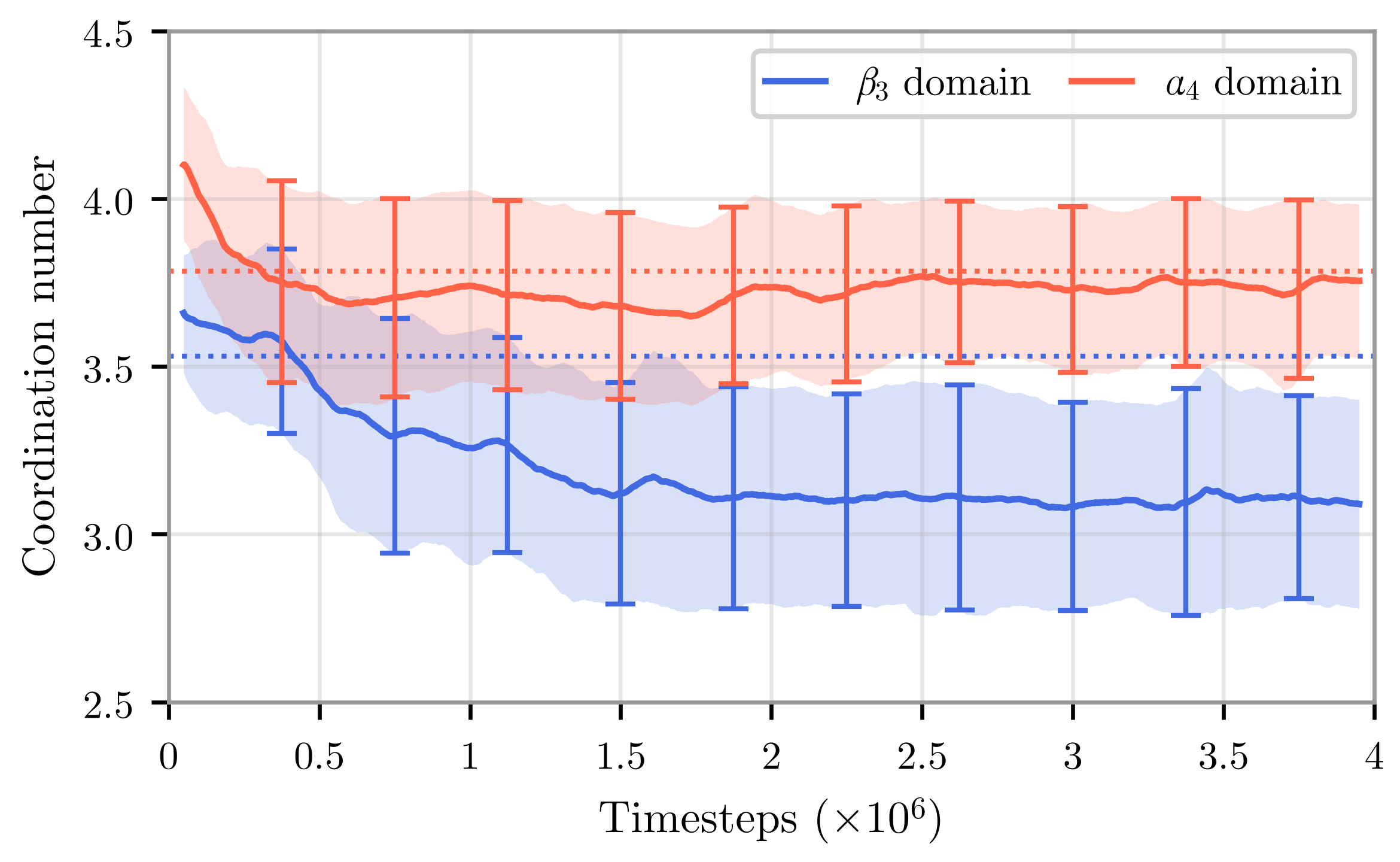}
  \caption[\textbf{Zinc coordination for MT2 in ALoRA.}]{\textbf{Zinc coordination for MT2 in ALoRA.}
    Coordination number of the Zn ions of each domain, $\mathrm{CN}_i=\sum_j\left[1+(r_{ij}/r_0)^6\right]^{-1}$ with $r_{ij}$ the distance between Zn ion $i$ and the centre of geometry of cysteine $j$ and $r_0=0.5$~nm, averaged over the Zn ions of the domain.
    Dotted lines give the same quantity in the starting AlphaFold3 structure. Solid lines are means, and shaded regions and error bars denote $\pm 1$ standard deviation over 10 trajectories (Sec. 4.3.2 of the main manuscript).}
    \label{fig:mt2_zncoord}
\end{figure}

\clearpage
\begin{figure}[htbp]
  \centering
  \includegraphics[width=\textwidth]{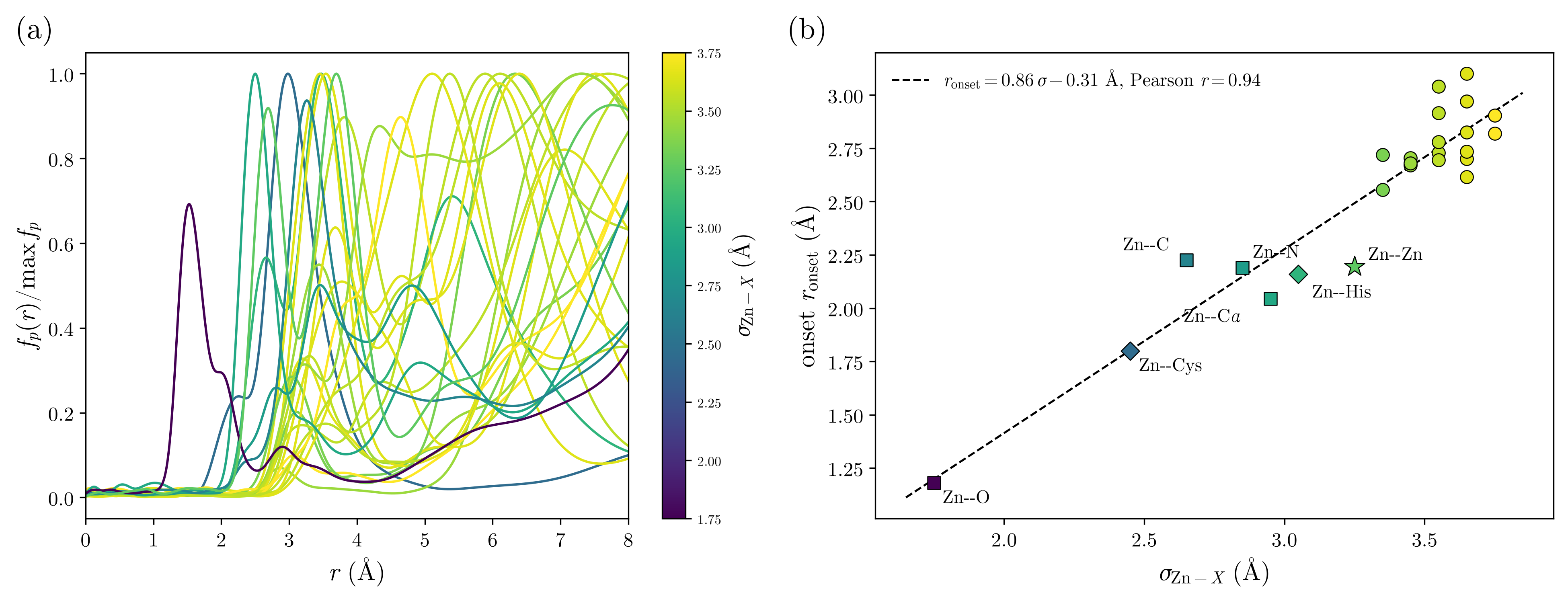}
  \caption[\textbf{The pair-specific ALoRA correction switches on at the
    excluded-volume radius of the prior.}]{\textbf{The pair-specific ALoRA correction switches on at the
    excluded-volume radius of the prior.}
    \textbf{(a)},~Norm-modulated RBF envelope
    $f_p(r)=\sum_j \lVert A_{:,j}^{(p)} \rVert_2\,\phi_j(r)$ of the ALoRA
    adapter, shown for all $25$ trainable Zn-containing bead pairs $p$ of the
    fine-tuned model of the main text ($r=1$) and normalized to its own maximum. Curves are
    coloured by the excluded-volume radius $\sigma_{\mathrm{Zn}-X}$ that the
    prior assigns to the same pair. Every envelope sits on a flat floor below
    $\sim$$2$~\AA{} and then rises steeply. The colour gradient along the rising
    edge shows that the ordering of the onsets follows the ordering of the
    prior radii.
    \textbf{(b)},~Onset of that rise, defined as the smallest distance at which
    $f_p$ has climbed $5\,\%$ of the way from its floor to its maximum, plotted
    against $\sigma_{\mathrm{Zn}-X}$. Marker shape encodes the partner bead:
    diamonds for side chains beads representing coordinating residues (Cys, His), squares for backbone beads (N, C$\alpha$, C, O), star for Zn--Zn and circles for all the remaining side chains beads. Labels are shown for the coordinating residues , backbone and Zn--Zn pairs only.
    The adapter learns, pair by pair, an activation distance that tracks the steric size of the corresponding bead, becoming active $0.77\pm0.16$~\AA{} inside $\sigma_{\mathrm{Zn}-X}$ (Pearson $r=0.94$), i.e.\ precisely where the repulsive prior starts to dominate and the network has to supply the compensating attractive coordination.
    The dashed line is a least-squares fit, $r_{\mathrm{onset}} = 0.86\,\sigma_{\mathrm{Zn}-X} - 0.31$~\AA{}. The slope below unity and the constant offset indicate a rescaling of the prior length scale rather than a reproduction of the prior itself. }
  \label{fig:lora_onset_vs_prior}
\end{figure}

\begin{figure}[htbp]
  \centering
  \includegraphics[width=\textwidth]{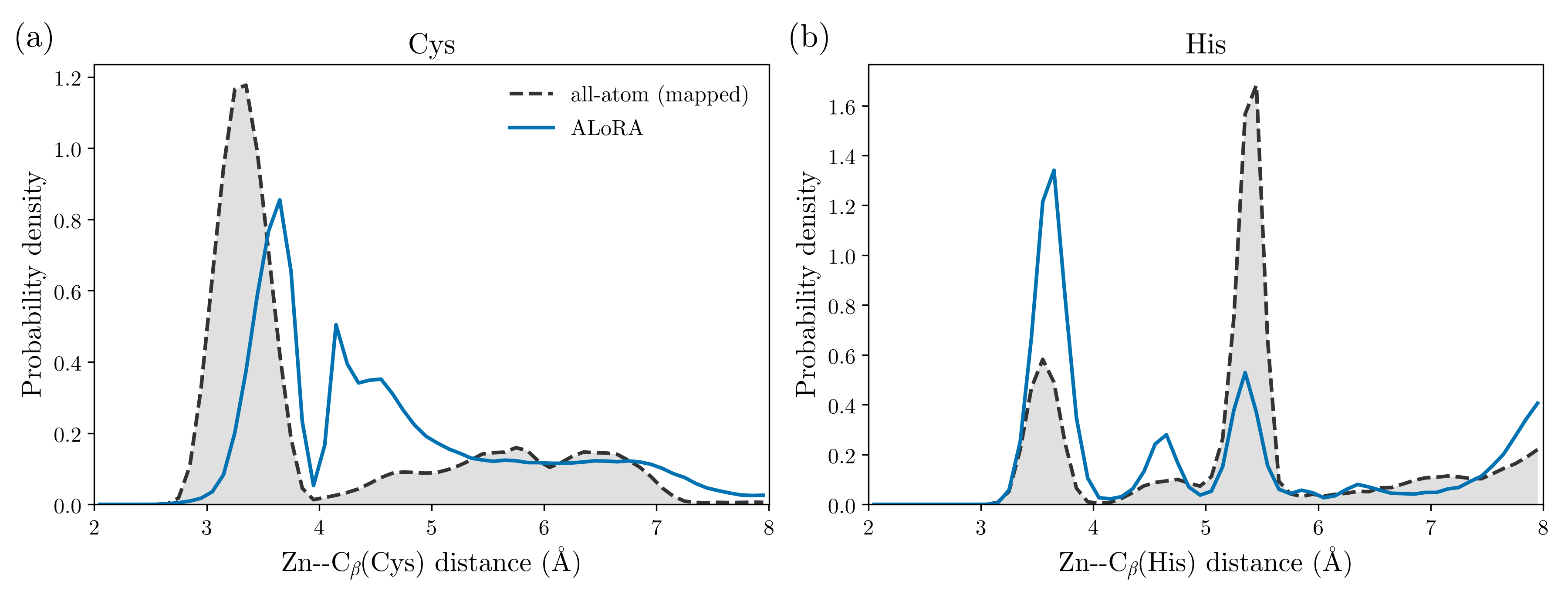}
  \caption[\textbf{Zn--C$_\beta$ distance distributions.}]{\textbf{Zn--C$_\beta$ distance distributions.} Distances between Zn and \textbf{(a)}~Cys and \textbf{(b)}~His C$_\beta$ beads up to 8~\AA, in the CG-mapped all-atom fine-tuning data (black dashed, shaded; 125 sites, one frame every 200~ps) and in the ALoRA simulations of the six zinc proteins (blue). First-shell Cys: 3.32~\AA{} (data) and 3.55~\AA{} (ALoRA). His: two positions, 3.56 and 5.38~\AA{} in the data (28 and 72\% of the contacts below 6~\AA) and 3.62 and 5.36~\AA{} with ALoRA (71 and 29\%). The native His of the test proteins all sit at the long position (5.2--6.0~\AA). Distances are not divided by the shell volume, since the systems differ in density. The standard-LoRA baselines are not shown: they lose the ion, and their rare contacts below 8~\AA{} do not form a comparable distribution.}
  \label{fig:zn_cb}
\end{figure}

\clearpage
\section{Hyperparameter sweeps, layer ablation and baselines}

\begin{figure}[htbp]
  \centering
  \includegraphics[width=\textwidth]{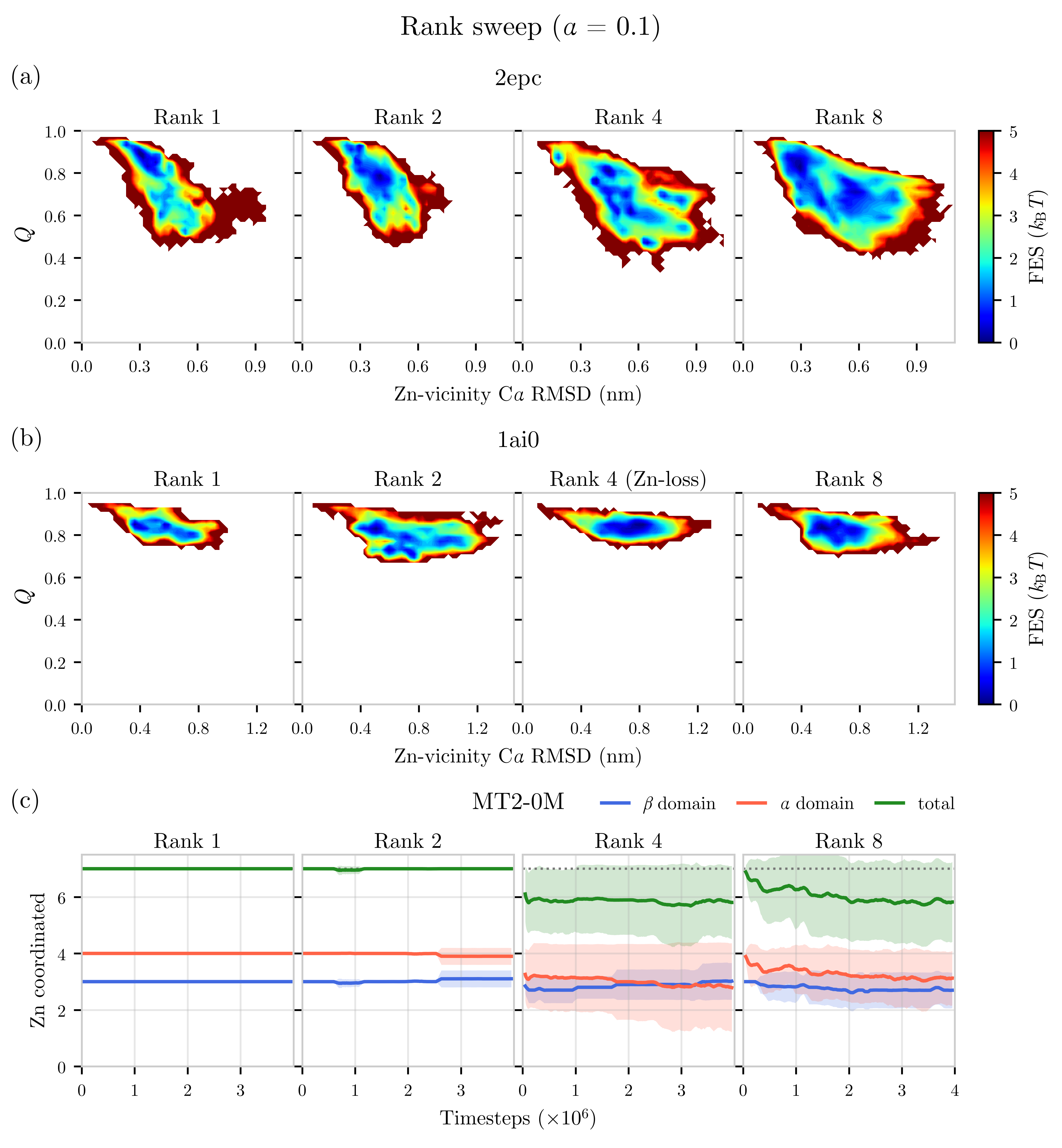}
  \caption[\textbf{Rank sweep}]{\textbf{Rank sweep}, $r\in\{1,2,4,8\}$ at $\alpha=0.1$ on \texttt{filter.0}. Rows: FES of 2EPC and 1AI0 and MT2 zinc coordination. Along the columns the different ranks. Panels labelled ``(Zn-loss)'' show analysis done on the apo replicas of the model since the ion was never retained.}
  \label{fig:grid_ranks}
\end{figure}

\begin{figure}[htbp]
  \centering
  \includegraphics[width=\textwidth]{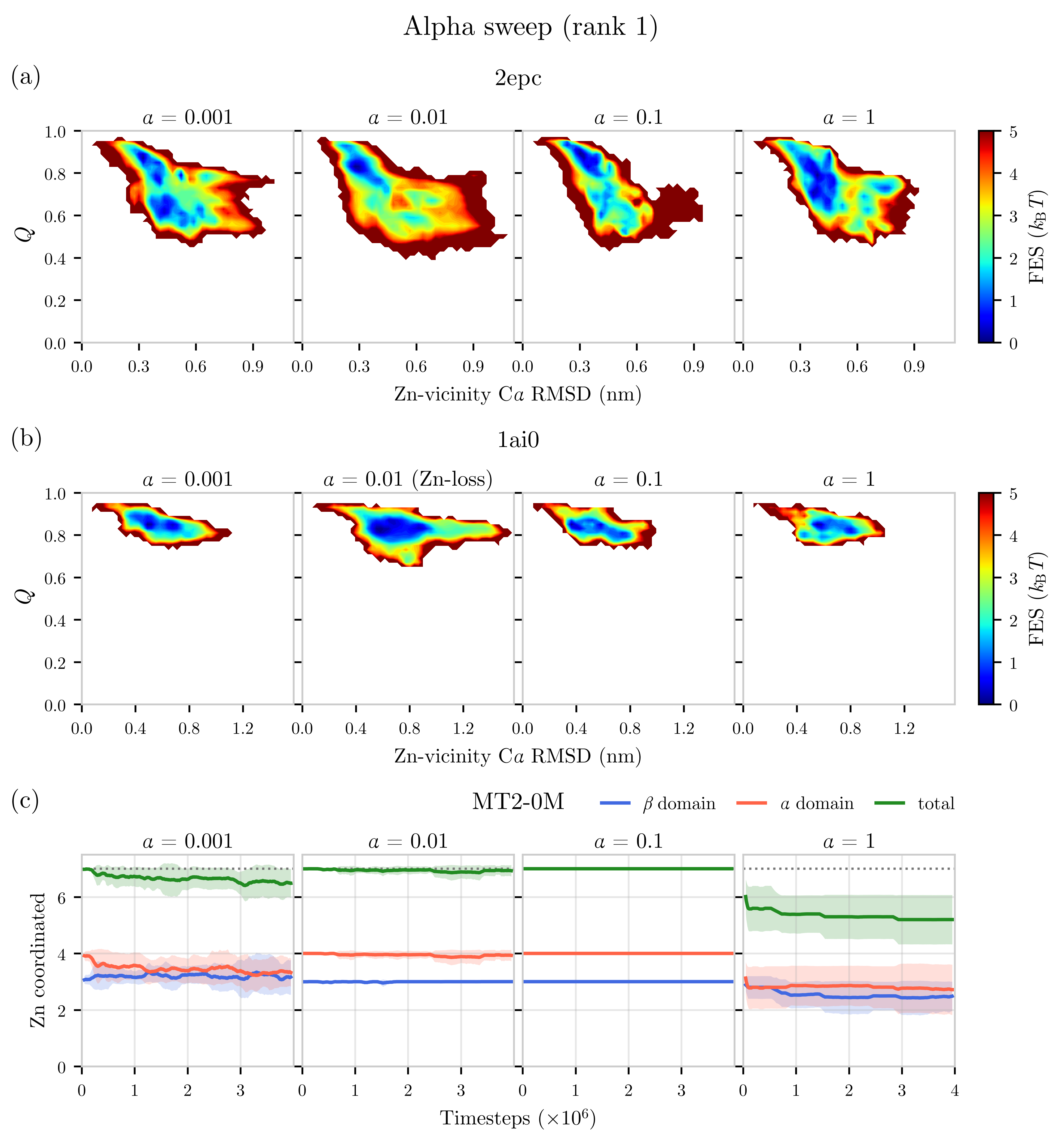}
  \caption[\textbf{Scaling sweep}]{\textbf{Scaling sweep}, $\alpha\in\{0.001,0.01,0.1,1\}$ at $r=1$, same layout as Fig.~\ref{fig:grid_ranks}.}
  \label{fig:grid_alphas}
\end{figure}

\begin{figure}[htbp]
  \centering
  \includegraphics[width=\textwidth]{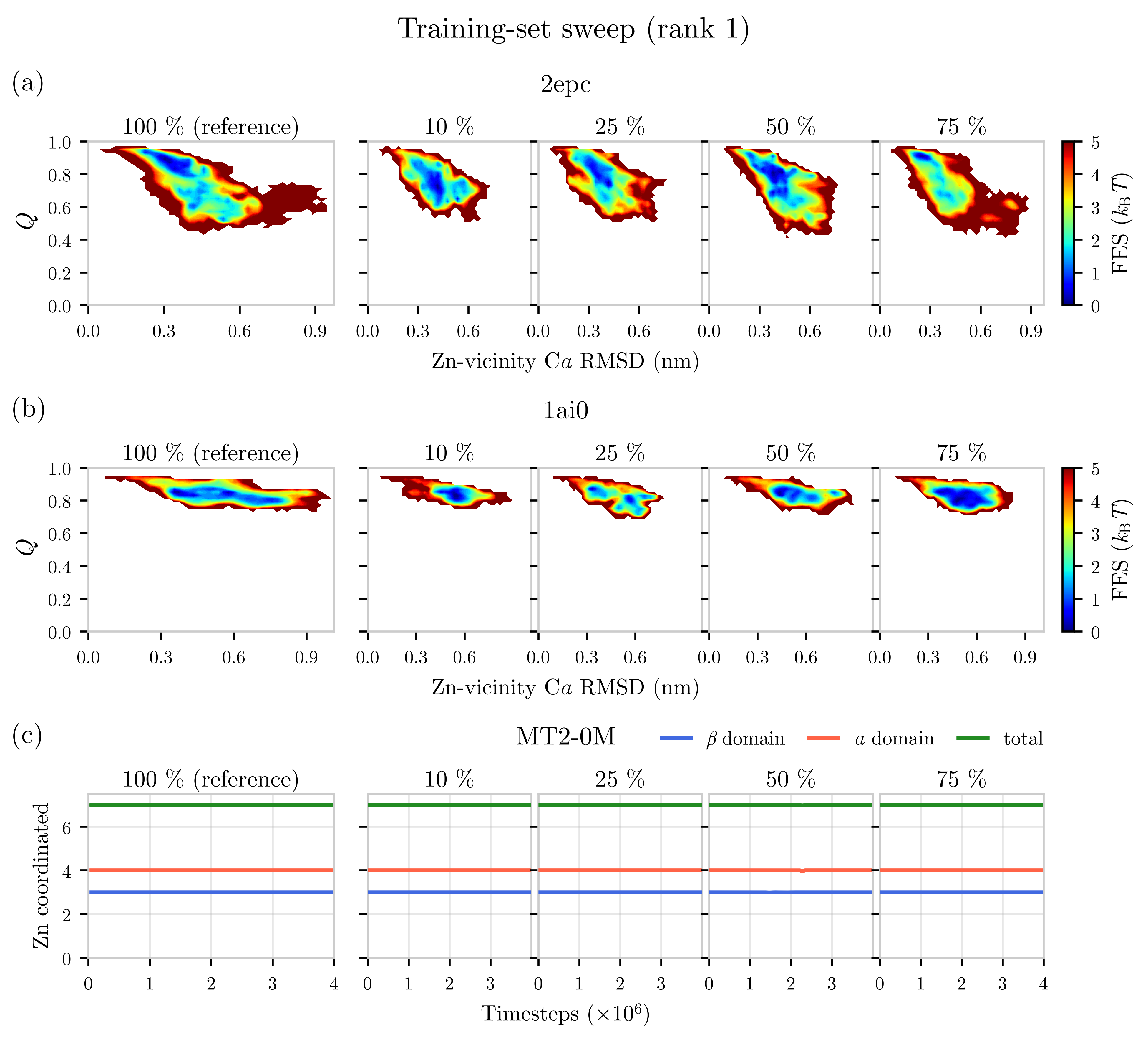}
  \caption[\textbf{Training-set size}]{\textbf{Training-set size}, 10, 25, 50, 75 and 100\% of the training frames of every site, at $r=1$, $\alpha=0.1$, same layout as Fig.~\ref{fig:grid_ranks}.}
  \label{fig:grid_dataset}
\end{figure}

\begin{figure}[htbp]
  \centering
  \includegraphics[width=\textwidth]{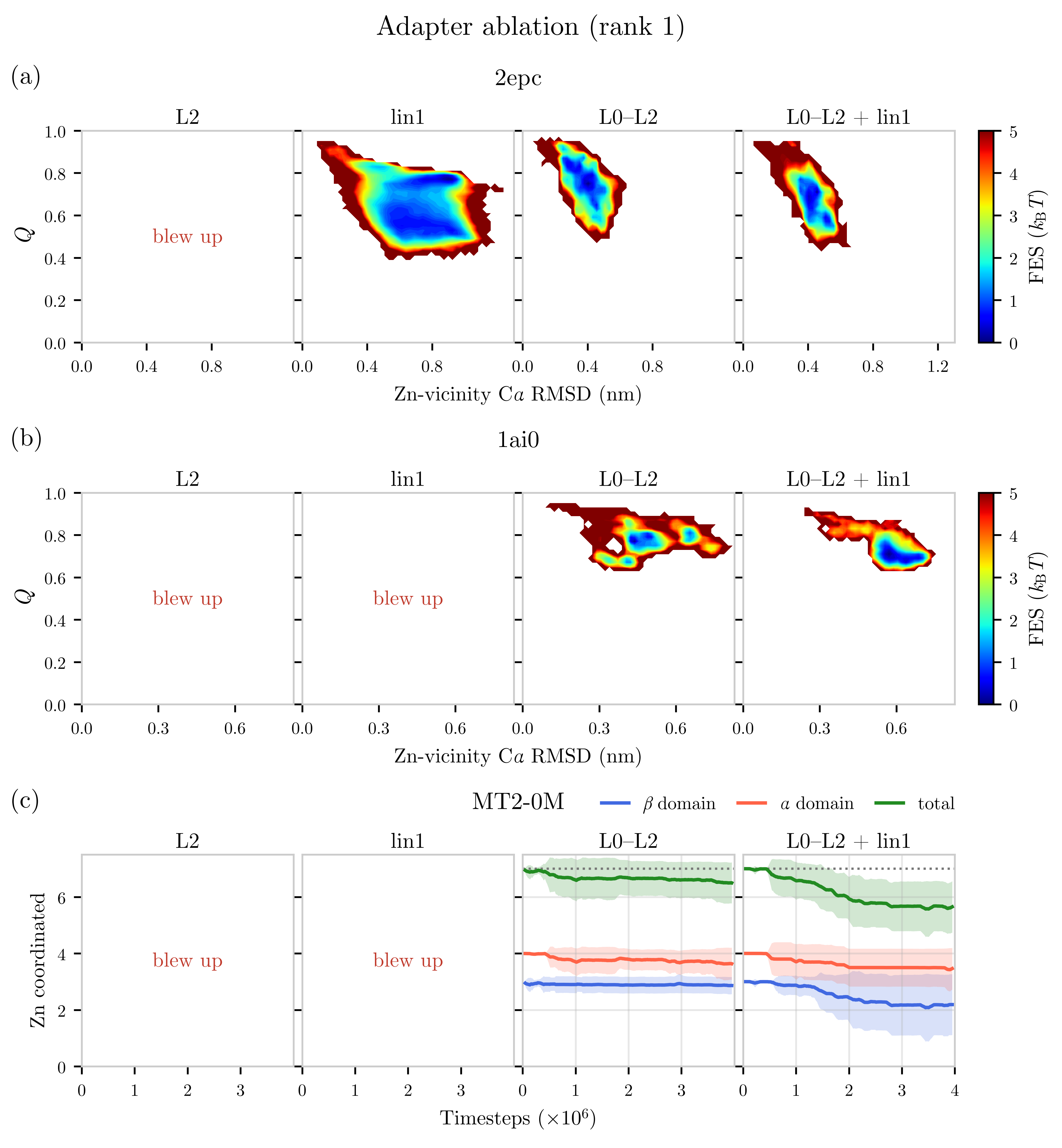}
  \caption[\textbf{Layer ablation}]{\textbf{Layer ablation} at $r=1$: pair-conditioned adapters on \texttt{filter.2} (L2), on \texttt{lin1}, on \texttt{filter.0}+\texttt{filter.2} (L0--L2) and on all three (L0--L2 + lin1), in the first interaction block, same layout as Fig.~\ref{fig:grid_ranks}. The reference, \texttt{filter.0} alone, is the $r=1$ column of Fig.~\ref{fig:grid_ranks}.}
  \label{fig:grid_ablation}
\end{figure}

The protocol is given in Methods, Sec.~4.5 of the main text. Figures~\ref{fig:grid_ranks}--\ref{fig:grid_ablation} show, for every model, the free-energy surfaces of 2EPC and 1AI0 (holo replicas) and the MT2 zinc retention. Table~\ref{tab:sweep-retention} summarizes retention across the sweeps.

\begin{table}[htbp]
\centering
\footnotesize
\setlength{\tabcolsep}{4pt}
\caption[\textbf{Zinc retention across the sweeps, ablation and baselines}]{\textbf{Zinc retention across the sweeps, ablation and baselines}. 2EPC and 1AI0: percentage (and number) of replicas classified as holo. MT2: Zn ions coordinated by cysteines over the last quarter of the runs (out of 7), mean $\pm$ s.d.\ over 10 replicas. The setup described in main ALoRA on \texttt{filter.0} with rank $r=1$, $\alpha=0.1$ and full dataset. Ablation: L0 = \texttt{filter.0}, L2 = \texttt{filter.2}, lin1 = \texttt{lin1}, all pair-conditioned and in the first interaction block. LoRA (filter.0) and LoRA (out-layer): standard, pair-agnostic baselines. A dashed line in the table means that the simulation became numerically unstable.}
\label{tab:sweep-retention}
\begin{tabular}{lllccc}
\toprule
Setup & Rank & Variant & 2epc (\%) & 1ai0 (\%) & MT2-0M (Zn) \\
\midrule
\multirow{4}{*}{Rank} & R1 & $\alpha = 0.1$ & 100 (40/40) & 100 (10/10) & $7.0 \pm 0.0$ \\
 & R2 & $\alpha = 0.1$ & 100 (40/40) & 80 (8/10) & $7.0 \pm 0.0$ \\
 & R4 & $\alpha = 0.1$ & 45 (18/40) & 0 (0/10) & $5.8 \pm 1.3$ \\
 & R8 & $\alpha = 0.1$ & 78 (31/40) & 80 (8/10) & $5.8 \pm 1.4$ \\
\midrule
\multirow{9}{*}{$\alpha$ sweep} & R1 & $\alpha = 0.001$ & 70 (28/40) & 90 (9/10) & $6.5 \pm 0.5$ \\
 & R1 & $\alpha = 0.01$ & 95 (38/40) & 0 (0/10) & $6.9 \pm 0.2$ \\
 & R1 & $\alpha = 1$ & 78 (31/40) & 30 (3/10) & $5.2 \pm 0.9$ \\
 & R2 & $\alpha = 0.001$ & 82 (33/40) & 90 (9/10) & $6.9 \pm 0.3$ \\
 & R2 & $\alpha = 0.01$ & 98 (39/40) & 100 (10/10) & $7.0 \pm 0.0$ \\
 & R2 & $\alpha = 1$ & 75 (30/40) & 40 (4/10) & $7.0 \pm 0.0$ \\
 & R4 & $\alpha = 0.001$ & 25 (10/40) & 30 (3/10) & $6.9 \pm 0.3$ \\
 & R4 & $\alpha = 0.01$ & 88 (35/40) & 50 (5/10) & $7.0 \pm 0.0$ \\
 & R4 & $\alpha = 1$ & -- & 0 (0/10) & $6.9 \pm 0.2$ \\
\midrule
\multirow{12}{*}{Training set} & R1 & 10\,\% & 65 (26/40) & 70 (7/10) & $7.0 \pm 0.0$ \\
 & R1 & 25\,\% & 72 (29/40) & 70 (7/10) & $7.0 \pm 0.0$ \\
 & R1 & 50\,\% & 88 (35/40) & 100 (10/10) & $7.0 \pm 0.0$ \\
 & R1 & 75\,\% & 100 (40/40) & 100 (10/10) & $7.0 \pm 0.0$ \\
 & R2 & 10\,\% & 30 (12/40) & 10 (1/10) & $7.0 \pm 0.0$ \\
 & R2 & 25\,\% & 5 (2/40) & 0 (0/10) & $7.0 \pm 0.0$ \\
 & R2 & 50\,\% & 78 (31/40) & 70 (7/10) & $6.9 \pm 0.3$ \\
 & R2 & 75\,\% & 65 (26/40) & 60 (6/10) & $7.0 \pm 0.0$ \\
 & R4 & 10\,\% & 45 (18/40) & 10 (1/10) & $7.0 \pm 0.0$ \\
 & R4 & 25\,\% & 78 (31/40) & 0 (0/10) & $6.9 \pm 0.1$ \\
 & R4 & 50\,\% & 70 (28/40) & 10 (1/10) & $6.9 \pm 0.3$ \\
 & R4 & 75\,\% & 5 (2/40) & 0 (0/10) & $2.8 \pm 0.7$ \\
\midrule
\multirow{12}{*}{Ablation} & R1 & L2 & -- & -- & -- \\
 & R1 & lin1 & 85 (34/40) & -- & -- \\
 & R1 & L0--L2 & 100 (40/40) & 70 (7/10) & $6.6 \pm 0.7$ \\
 & R1 & L0--L2 + lin1 & 68 (27/40) & 20 (2/10) & $5.6 \pm 0.9$ \\
 & R2 & L2 & 100 (40/40) & 10 (1/10) & $6.9 \pm 0.2$ \\
 & R2 & lin1 & -- & 10 (1/10) & $6.9 \pm 0.3$ \\
 & R2 & L0--L2 & 12 (5/40) & 20 (2/10) & $2.9 \pm 1.2$ \\
 & R2 & L0--L2 + lin1 & 15 (6/40) & 0 (0/10) & $3.5 \pm 1.8$ \\
 & R4 & L2 & 100 (40/40) & 70 (7/10) & -- \\
 & R4 & lin1 & 85 (34/40) & 0 (0/10) & -- \\
 & R4 & L0--L2 & -- & 10 (1/10) & $5.4 \pm 1.3$ \\
 & R4 & L0--L2 + lin1 & 72 (29/40) & 40 (4/10) & $5.8 \pm 1.4$ \\
\midrule
\multirow{2}{*}{LoRA (filter.0)} & R1 &  & 0 (0/40) & 0 (0/10) & $0.7 \pm 1.0$ \\
 & R2 &  & 5 (2/40) & 0 (0/10) & $1.2 \pm 0.6$ \\
\midrule
\multirow{2}{*}{LoRA (out-layer)} & R1 &  & 0 (0/40) & 10 (1/10) & $2.3 \pm 1.6$ \\
 & R2 &  & 0 (0/40) & 0 (0/10) & $0.2 \pm 0.6$ \\
\bottomrule
\end{tabular}
\end{table}

\begin{table}[htbp]

    \centering
    \caption[\textbf{Zinc retention of ALoRA and a parameter-matched standard LoRA.}]{\textbf{Zinc retention of ALoRA and a parameter-matched standard LoRA.} ALoRA ($r=1$) is compared with a standard, pair-agnostic LoRA on the same layer (\texttt{filter.0}) with rank $r=26$ and same $\alpha/r=0.1$. The two models have the same 5{,}120 trainable parameters. Both use the checkpoint after 100 epochs and the same starting configurations and replicas.}
    \label{tab:retention-R26}
    \begin{tabular}{lccc}
    \toprule
    & & \multicolumn{1}{c}{\textbf{ALoRA, $r=1$}} & \multicolumn{1}{c}{\textbf{LoRA (filter.0), $r=26$}} \\
    \cmidrule(lr){1-2} \cmidrule(lr){3-4}
    \textbf{System} & \textbf{Rep.} & Bound & Bound \\
    \midrule
    1K81 & 40 & 40 & 39  \\
    2YRH & 40 & 36 & 9   \\
    2EPC & 40 & 40 & 19  \\
    1AI0 & 10 & 10 & 9 \\
    5BQ1 & 4 & 2 & 2 \\
    7SEK & 30 & 27 & 9 \\
    Total & 164 & 155 (94\,\%) & 87 (53\,\%) \\
    \midrule
    MT2 (Zn/7) & 10 & \multicolumn{1}{c}{$7.0 \pm 0.0$} & \multicolumn{1}{c}{$5.8 \pm 1.0$} \\
    \bottomrule
    \end{tabular}

\end{table}

\clearpage
\section{Methods}

\begin{table}[htbp]
  \centering
  \caption[\textbf{MetalPDB site entries used.}]{\textbf{MetalPDB site entries used.} Metal (Zn) PDB site entries used to build the fine-tuning dataset: 125 sites drawn from MetalPDB~\cite{putignano2018metalpdb} entries.}
  \label{tab:zn-pdb-entries}
  \begin{tabular}{lllll}
    \toprule
    \texttt{1fn9\_1} & \texttt{2k7r\_1} & \texttt{3epz\_1} & \texttt{3v2d\_109} & \texttt{4qts\_2} \\
    \texttt{1jjd\_1} & \texttt{2kak\_1} & \texttt{3flo\_3} & \texttt{3wup\_1} & \texttt{4tzu\_3} \\
    \texttt{1jm7\_1} & \texttt{2kak\_2} & \texttt{3h0l\_1} & \texttt{3wwq\_1} & \texttt{4u9k\_4} \\
    \texttt{1lpv\_2} & \texttt{2kvh\_1} & \texttt{3h6l\_1} & \texttt{4bmj\_12} & \texttt{4y12\_1} \\
    \texttt{1rmd\_1} & \texttt{2l62\_1} & \texttt{3h8v\_1} & \texttt{4c3b\_2} & \texttt{4zdt\_1} \\
    \texttt{1twf\_6} & \texttt{2lri\_1} & \texttt{3hna\_1} & \texttt{4cgz\_1} & \texttt{5caw\_6} \\
    \texttt{1u6g\_3} & \texttt{2lua\_1} & \texttt{3ifu\_2} & \texttt{4coj\_3} & \texttt{5ccv\_4} \\
    \texttt{1un6\_9} & \texttt{2mq1\_1} & \texttt{3ir9\_1} & \texttt{4ddu\_1} & \texttt{5czo\_2} \\
    \texttt{1v5n\_2} & \texttt{2mrf\_1} & \texttt{3j9d\_1} & \texttt{4dxh\_2} & \texttt{5elh\_4} \\
    \texttt{1vyx\_1} & \texttt{2naa\_1} & \texttt{3jb9\_2} & \texttt{4e2v\_1} & \texttt{5erc\_2} \\
    \texttt{1wd2\_1} & \texttt{2olm\_1} & \texttt{3jb9\_7} & \texttt{4fc8\_1} & \texttt{5fd3\_1} \\
    \texttt{1wim\_1} & \texttt{2pv0\_1} & \texttt{3lyr\_1} & \texttt{4fo9\_1} & \texttt{5fd3\_2} \\
    \texttt{1wjv\_1} & \texttt{2v89\_3} & \texttt{3mhs\_2} & \texttt{4gel\_1} & \texttt{5i8b\_3} \\
    \texttt{1x0t\_1} & \texttt{2v9k\_1} & \texttt{3mhs\_8} & \texttt{4h12\_1} & \texttt{5ij8\_1} \\
    \texttt{1z3i\_1} & \texttt{2vf7\_3} & \texttt{3mlp\_1} & \texttt{4hc9\_1} & \texttt{5ij8\_3} \\
    \texttt{2b9d\_1} & \texttt{2xoc\_2} & \texttt{3nnq\_1} & \texttt{4hsu\_3} & \texttt{5ikf\_1} \\
    \texttt{2dip\_2} & \texttt{2xoc\_4} & \texttt{3ny3\_1} & \texttt{4i1h\_6} & \texttt{5kkl\_1} \\
    \texttt{2e5s\_1} & \texttt{2xzl\_4} & \texttt{3ooi\_2} & \texttt{4k95\_17} & \texttt{5kkl\_2} \\
    \texttt{2ghf\_2} & \texttt{3asl\_3} & \texttt{3pih\_3} & \texttt{4kbl\_7} & \texttt{5lpi\_1} \\
    \texttt{2hqh\_1} & \texttt{3av4\_2} & \texttt{3ql9\_2} & \texttt{4kyw\_1} & \texttt{5ls6\_1} \\
    \texttt{2i1o\_1} & \texttt{3axs\_1} & \texttt{3ts2\_1} & \texttt{4mi0\_1} & \texttt{5ls6\_3} \\
    \texttt{2jox\_1} & \texttt{3c10\_2} & \texttt{3ts2\_3} & \texttt{4mi0\_2} & \texttt{5mq0\_6} \\
    \texttt{2jun\_3} & \texttt{3c5k\_1} & \texttt{3u9g\_2} & \texttt{4n4h\_1} & \texttt{5oqd\_2} \\
    \texttt{2jvx\_1} & \texttt{3coq\_1} & \texttt{3uej\_3} & \texttt{4n9f\_11} & \texttt{5uam\_1} \\
    \texttt{2k0a\_1} & \texttt{3d06\_1} & \texttt{3ux8\_1} & \texttt{4pt5\_1} & \texttt{5wau\_7} \\
    \bottomrule
  \end{tabular}
\end{table}

\begin{table}[htbp]
    \centering
    \caption[\textbf{Summary of system simulation setup.}]{\textbf{Summary of system simulation setup.} Summary of the benchmark and test systems: PDB structure ID (the MT2 structure was taken from an AlphaFold3~\cite{abramson2024accurate} prediction), first coordination shell of the metal site(s), simulation length and number of independent replicas. The zinc proteins were also simulated without their metal, from the same configurations and with the same number of replicas, with the pre-trained model and with ALoRA.}
    \label{tab:test-systems}
    \begin{tabular}{llcc}
        \toprule
        \textbf{PDB Code} & \textbf{Specifics} & \textbf{Time (10$^6$ ts)} & \textbf{Num. of Replicas}\\
        \midrule
        2RVD     & Benchmark, chignolin          & 4 & 90 \\
        2JOF     & Benchmark, TRPcage            & 4 & 70 \\
        1AI0     & Mononuclear, \textit{His}$_3$ & 2 & 10 \\
        1K81     & Mononuclear, \textit{Cys}$_4$ & 2 & 40 \\
        2EPC     & Mononuclear, \textit{Cys}$_3$\textit{His}$_1$   & 2 & 40\\
        2YRH     & Mononuclear, \textit{Cys}$_2$\textit{His}$_2$   & 2 & 40\\
        5BQ1     & Mononuclear, \textit{Cys}$_2$\textit{His}$_1$   & 2 & 4 \\
        7SEK     & Multinuclear (2 Zn), \textit{Cys}$_4$ and \textit{Cys}$_2$\textit{His}$_2$ & 2 & 30\\
        MT2      & Multinuclear (7 Zn), $\beta$ domain 3 Zn, $\alpha$ domain 4 Zn & 4 & 10\\
        \bottomrule
    \end{tabular}
\end{table}

\begin{table}[htbp]
    \centering
    \caption[\textbf{Sequence overlap between the test proteins and the fine-tuning sites.}]{\textbf{Sequence overlap between the test proteins and the fine-tuning sites.} None of the test proteins is among the 125 fine-tuning sites (Table~\ref{tab:zn-pdb-entries}). For each test protein we run Smith--Waterman local alignment~\cite{smith1981identification} against any of the fine-tuning fragments, over alignments of at least 8 residues. The fragments contain 2{,}426 residues in total. No test protein shares more than 12 aligned residues with any fragment.}
    \label{tab:seq-identity}
    \begin{tabular}{lccc}
        \toprule
        \textbf{System} & \textbf{Identity} & \textbf{Aligned residues} & \textbf{Fine-tuning site} \\
        \midrule
        1K81 & 62\% & 8 & \texttt{2jun\_3} \\
        2YRH & 58\% & 12 & \texttt{4mi0\_1} \\
        2EPC & 62\% & 8 & \texttt{1jjd\_1} \\
        1AI0 & 67\% & 9 & \texttt{2xzl\_4} \\
        5BQ1 & 67\% & 9 & \texttt{3uej\_3} \\
        7SEK & 67\% & 9 & \texttt{2hqh\_1} \\
        MT2  & 75\% & 8 & \texttt{4coj\_3} \\
        \bottomrule
        \end{tabular}
\end{table}

\end{document}